\documentclass[fleqn,usenatbib,useAMS]{mnras}
\usepackage{natbib}
\usepackage{hyperref}
\usepackage{amsmath}
\usepackage{float}
\usepackage{threeparttable}
\usepackage{lineno}
\usepackage{amssymb}
\usepackage{graphicx}
\usepackage{multicol}        
\usepackage{bm}		
\usepackage{pdflscape}	
\usepackage{latexsym}
\usepackage[authoryear]{natbib}
\usepackage{bm,nicefrac}
\usepackage{graphicx,mathtools,kantlipsum}
\usepackage{caption}

\newcommand{\Msolar}{$M_{\odot}$}

\newcommand{\am}{$'$}
\newcommand{\kps}{km s$^{-1}$}

\newcommand{\htwo}{H\,{\sc ii}}
\newcommand{\hone}{H\,{\sc i}}

\title[Intertwined Substructures and HFSs in G351]{Intertwined Substructures and Hub--Filament Systems Associated with Star Formation in the Massive Filament G351.77$-$0.53}
\author[Maity et al.]
{A.~K. Maity$^{1,2}$\thanks{aruokumarmaity123@gmail.com}, L.~K. Dewangan$^{1}$, Ram K. Yadav$^{3}$, O.~R.~Jadhav$^{1, 4}$, \newauthor N.\ A.\ Sandoval-Garrido$^{5}$, D.~K. Ojha$^{6}$,  Amelia M.\ Stutz$^{5}$, H.~Sano$^{2}$, and \newauthor Saurabh Sharma$^{7}$\\ 
$^{1}$Astronomy \& Astrophysics Division, Physical Research Laboratory, Navrangpura, Ahmedabad 380009, India \\
$^{2}$Faculty of Engineering, Gifu University, 1-1 Yanagido, Gifu 501-1193, Japan\\
$^{3}$National Astronomical Research Institute of Thailand (Public Organization), 260 Moo 4, T. Donkaew, A. Maerim, Chiangmai 50180, Thailand\\
$^{4}$Indian Institute of Technology Gandhinagar Palaj, Gandhinagar 382355, India\\
$^{5}$Departamento de Astronom\'{i}a, Universidad de Concepci\'{o}n, Casilla 160-C, Concepci\'{o}n, Chile\\
$^{6}$Department of Astronomy and Astrophysics, Tata Institute of Fundamental Research, Homi Bhabha Road, Mumbai 400 005, India\\
$^{7}$Aryabhatta Research Institute of Observational Sciences, Manora Peak, Nainital 263001, India}
\begin{document}
\date{ }
\pagerange{\pageref{firstpage}--\pageref{lastpage}} \pubyear{2026}
\maketitle
\label{firstpage}
\begin{abstract}
We present a detailed observational study of the massive filament G351.77$-$0.53 (hereafter G351). The spatial distribution of young stellar objects (YSOs) indicates active star formation along the filament, with enhanced activity concentrated in localized regions. G351 hosts several massive clumps identified as potential or ongoing sites of massive star formation. The critical line-mass analysis suggests that the filament is near-critical to marginally supercritical, consistent with its relatively low star formation efficiency. The Spitzer 8~$\mu$m image reveals filamentary substructures in G351, while ALMA N$_2$H$^{+}$(1–0) observations reveal that the velocity-coherent filamentary structures exhibit an intertwined morphology within the massive filament. The intersections of these substructures are spatially associated with massive clumps and peaks in the YSO surface density. Using N$_2$H$^{+}$(1--0) data, we identify multiple parsec-scale candidate hub--filament systems (HFSs) in G351. Fitting the N$_2$H$^{+}$(1--0) spectra with {\tt SCOUSEPY} reveals multiple Gaussian velocity components. 
The number of velocity components and the velocity dispersion both increase toward the hubs. In the outer filamentary regions, relative motions between distinct velocity components make a substantial contribution to the kinetic energy. These kinematic features are possibly associated with the merging of parsec-scale filaments during HFS formation.
Overall, G351 is an intriguing massive filament with intertwined filamentary substructures and several parsec-scale candidate HFSs. These intertwined substructures, together with small-scale ($\sim$1 pc) filamentary gas flows, may contribute to the formation of high-density regions conducive to massive star formation.
\end{abstract}
{\bf 
\begin{keywords}
	ISM: clouds, structure, kinematics and dynamics, HII regions, and individual objects: IRDC G351.77$-$0.53 -- stars: protostars
\end{keywords}}

\section{Introduction}
\label{sec_intro_G351}
Interstellar filaments play a crucial role in star formation \citep[e.g.,][and references therein]{andre_2010, Peretto_2013AA, Anderson_2021MNRAS, Hacar_2023ASPC, Rigby_2024MNRAS}. Multiwavelength observations, spanning optical to millimeter (mm), have revealed that filamentary structures are ubiquitous in molecular clouds and are closely associated with the formation of dense cores and stars \citep[e.g.,][]{myers_2009,schuller_2009, Peretto_2010ApJ, Molinari10b, Menshchikov_2010AA, Kainulainen_2013AA, Andre_2014prpl,Mattern_2018AA,Schisano_2020MNRAS,Ge_2022ApJS,Yingxi_2026AA}. Filaments are often modeled as isolated cylindrical structures, allowing estimation of critical mass per unit length (i.e., line-mass) required for their gravitational collapse and the onset of star formation \citep[e.g.,][]{Ostriker_1964ApJ,Fiege_2000MNRAS,Henshaw_2014MNRAS}. However, filamentary molecular clouds can also be viewed as highly hierarchical networks, reflecting their complex nature \citep[see Section~4.4 in][]{Hacar_2023ASPC}. Such hierarchical gas distributions in filamentary molecular clouds have been observed in Orion A, NGC~6334, infrared dark cloud (IRDC)~G333.73$+$0.37, IRDC~G11.11$-$0.12, and W33 complex \citep[e.g.,][]{Hacar_2018AA, Shimajiri_2019AA,Suri_2019AA,Dewangan2023ApJ,Dewangan_2024MNRAS,Dewangan_2025_W33}. 

Multiple filaments may share a common junction, known as a hub. Such configurations are commonly referred to as hub–filament structures or systems (HFSs; \citealt{myers_2009}). In these systems, gas is funneled along the filaments toward the hubs, where it accumulates and creates favorable conditions for massive star formation (MSF; e.g., \citealt{motte_2018,Zhang2024AA,Anderson_2026}). Numerous studies over the past decade have investigated HFSs \citep[e.g.,][]{kirk_2013,Peretto_2013AA, Peretto_2014, trevino19, Kumar_2020, Liu_2021AA, Dewangan_2023JApA, maity_W31, Maity_2024_G321, Seshadri_2024MNRAS, Zhang2024AA}. Most of these systems were identified using \textit{Spitzer} mid-infrared and \textit{Herschel} far-infrared observations, together with mm/sub-mm continuum and molecular-line data. In recent years, high-resolution mm/sub-mm interferometric observations have revealed several parsec-scale HFSs (i.e., $\lesssim 1$~pc), highlighting their important role in mass transport at these scales \citep[e.g.,][]{Anderson_2021MNRAS,Rigby_2024MNRAS,Zhou_2022MNRAS,Zhen_2025AA,Anderson_2026,Dewangan_2026MNRAS,Dewangan_2026ApJ_MonR2}. However, observational studies of parsec-scale HFSs remain limited in the literature.

Owing to their high spatial resolution, \textit{Spitzer} mid-infrared observations have been widely used to study IRDCs across the Galactic plane and have revealed numerous filamentary substructures within them \citep[e.g.,][]{Peretto_2010ApJ,Kainulainen_2013AA, Butler_2014ApJ, Anderson_2021MNRAS, Dewangan_2023, Dewangan_2025_W33, Jadhav_2026ApJ}. 
Among these, intertwined filamentary features stand out as complex networks of overlapping and interconnected filaments, with \citet{Dewangan_2023} showing that their intersection regions in the IC~5146 dark streamer host parsec-scale HFSs (see Figure~3 therein) and are associated with ongoing star formation. Similar two-layered hierarchical patterns are also observed in other massive filaments, including G35.39$-$0.33, Orion Integral Filament, G140.6$+$0.8, and IRDC~G11.11$-$0.12 \citep[e.g.,][]{Henshaw_2014MNRAS, Hacar_2018AA, Dewangan_2021MNRAS, Dewangan_2024MNRAS}. 
However, observational evidence for intertwined filamentary substructures and parsec-scale HFSs, as well as their coexistence within individual filamentary clouds, remains scarce. High-resolution multiwavelength observational studies are therefore needed to determine whether these structures represent sites of enhanced mass accumulation, efficient gas transport, or the early stages of HFS formation, thereby constraining their role in star formation. To address this, we investigate the substructures, velocity distribution, and star-forming activity of the G351.77$-$0.53 filament (hereafter G351).

In Figure~\ref{G351_Spitzer_map}a, Spitzer 8~$\mu$m image reveals G351 as an infrared-dark feature, caused by the absorption of background mid-infrared emission. Previous studies have reported a wide range of distances for G351 \citep[i.e., $d =$ 0.7--2.7~kpc;][]{MacLeod_1998AJ,Miettinen2006AA,Leurini_2011AA,Motte_2022AA}. However, based on Gaia parallax measurements toward G351, \citet{Reyes-Reyes_2024MNRAS} extimated a more reliable distance of $\sim2.0\pm0.14$~kpc, which we adopt in this study. \citet{Reyes-Reyes_2024MNRAS} derived the H$_2$ column density (i.e., $N$(H$_2$)) map, and estimated the total mass of G351 to be $\sim 1.02 \times 10^4 M_{\odot}$ within an area of $\sim$11 pc$^2$. 
The star formation efficiency of this filament (SFE $\sim$0.017) is lower than that of Orion~A ($\sim$0.030) and below the median value found for local molecular clouds at $d < 1.4$~kpc ($\sim$0.038; \citealt{Reyes-Reyes_2024MNRAS} and references therein). 
G351 is associated with a well-studied protostellar cluster that has been extensively explored, including recent continuum and molecular line observations from the Atacama Large Millimeter/Submillimeter Array (ALMA)--Initial Mass Function (IMF) survey \citep{Motte_2022AA,Gutierrez_2024AA,Sandoval-Garrido_2025AA}. This cluster is a well-known massive star-forming complex associated with IRAS~17233--3606 (see the cross symbol in Figure~\ref{G351_Spitzer_map}a), which exhibits Class~II CH$_3$OH maser emission \citep[][]{Walsh_1998MNRAS,Valtts_1999MNRAS,Goedhart_2004MNRAS}, strong outflow activity \citep[][]{Klaassen_2015AA,Towner_2024ApJ}, and several {\htwo} regions \citep[][]{Zapata_2008AJ}. Recent work by \citet{Beuther_2025AA} employing multi-scale molecular line observations has uncovered a hierarchical organization of gas flows connecting the parent clouds to the central protostars. Although coherent motions are detected across most scales, the innermost zone reveals complex and turbulent features, attributed to the combined influence of accretion, feedback-driven outflows, and cluster dynamical activity. While previous studies have primarily focused on the protostellar cluster associated with IRAS~17233$-$3606, the other regions of G351 remain largely unexplored in high-resolution molecular line observations. Its relatively close distance ($d \sim 2$ kpc) makes it well suited for resolving its substructures. We therefore focus on the regions of G351 outside the influence of the active protocluster, where the gas kinematics are expected to be only weakly affected by ongoing star formation, providing a unique opportunity to probe the initial conditions and physical processes of star formation.

The paper is outlined as follows. In Section~\ref{sec_obser_G351}, we describe in detail the observational data sets used in this study. Section~\ref{sec_results_G351} presents the main results derived from the data analysis. These results are discussed in Section~\ref{Discussion_G351}. Finally, Section~\ref{Summary_G351} summarizes the key findings and conclusions of this work.

\section{Data sets}
\label{sec_obser_G351}
In this work, we used Spitzer Galactic Legacy Infrared Mid-Plane Survey Extraordinaire (GLIMPSE) 8~$\mu$m image \citep[resolution $\sim$2$''$;][]{Benjamin_2003}. We examined the large-scale gas distribution around G351 using Planck$+$APEX Telescope Large Area Survey of the Galaxy (ATLASGAL) 870~$\mu$m continuum data \citep[resolution $\sim$21$^{\prime\prime}$;][]{Csengeri_2016AA} and $^{12}$CO(1--0) molecular line data from Three-mm Ultimate Mopra Milky Way Survey \citep[ThrUMMS;][]{Barnes_2015ApJ,Barnes_2025ApJS}. The $^{12}$CO(1--0) data have an angular resolution of $\sim$72$^{\prime\prime}$, a velocity channel width of $\sim$0.35~km~s$^{-1}$, and an rms noise per channel of $\sim$1.26~K. The ionized emission is traced using SARAO MeerKAT Galactic Plane Survey (SMGPS) 1.3~GHz radio continuum data, which have an rms noise level of $\sim$20~$\mu$Jy~beam$^{-1}$ and an angular resolution of $\sim$8$''$ \citep[][]{Goedhart_2024MNRAS}.

To investigate the gas morphology of G351 and its associated velocity field in detail, we used high-resolution ($\sim$2$^{\prime\prime}$) N$_2$H$^{+}$(1--0) molecular line data obtained from ALMA archive (project code: 2023.1.00415.S; PI: Stutz, Amelia). This study is based on ALMA 12-m array observations, which offer higher angular resolution required for our analysis. As part of this ALMA project, two fields were observed in Band~3. The northern field is centered at RA (J2000) = 17$^{\rm h}$26$^{\rm m}$30.844$^{\rm s}$, Dec (J2000) = $-$36$^\circ$06$'$03\rlap{$^{\prime\prime}$}\,.17. The beam size of this N$_2$H$^{+}$ data is $\sim$2\rlap{$^{\prime\prime}$}\,.58 $\times$ 1\rlap{$^{\prime\prime}$}\,.93 (i.e., $\sim$0.025~pc~$\times$ 0.019~pc at 
$d = 2$ kpc). The southern field is centered at RA = 17$^{\rm h}$26$^{\rm m}$46.003$^{\rm s}$, Dec = $-$36$^\circ$11$'$42\rlap{$^{\prime\prime}$}\,.20, with a beam size of $\sim$2\rlap{$^{\prime\prime}$}\,.41 $\times$ 1\rlap{$^{\prime\prime}$}\,.77. 
To obtain velocity measurements unaffected by hyperfine blending, we used the singlet component of N$_2$H$^{+}$(1–0) ($F_1 = 0$--1), with a rest frequency of 93,176.265 MHz \citep{Remijan_2007AAS}. This component is well isolated from the other hyperfine lines (see Appendix~\ref{appendix_hyperfine} for details), and all velocities reported in this work are referenced to this component.
For both the northern and southern fields, the velocity channel width of the N$_2$H$^{+}$(1–0) data is $\sim$0.1~km~s$^{-1}$, and the rms noise per channel ($\sigma_{\mathrm{rms}}$) is $\sim$8~mJy~beam$^{-1}$. 

\section{Results}
\label{sec_results_G351}
\subsection{Clump Properties and Massive Star-Forming Activity in G351} \label{sec_phy_env_G351}
\begin{figure*}
\centering
\includegraphics[width= 1.0\textwidth]{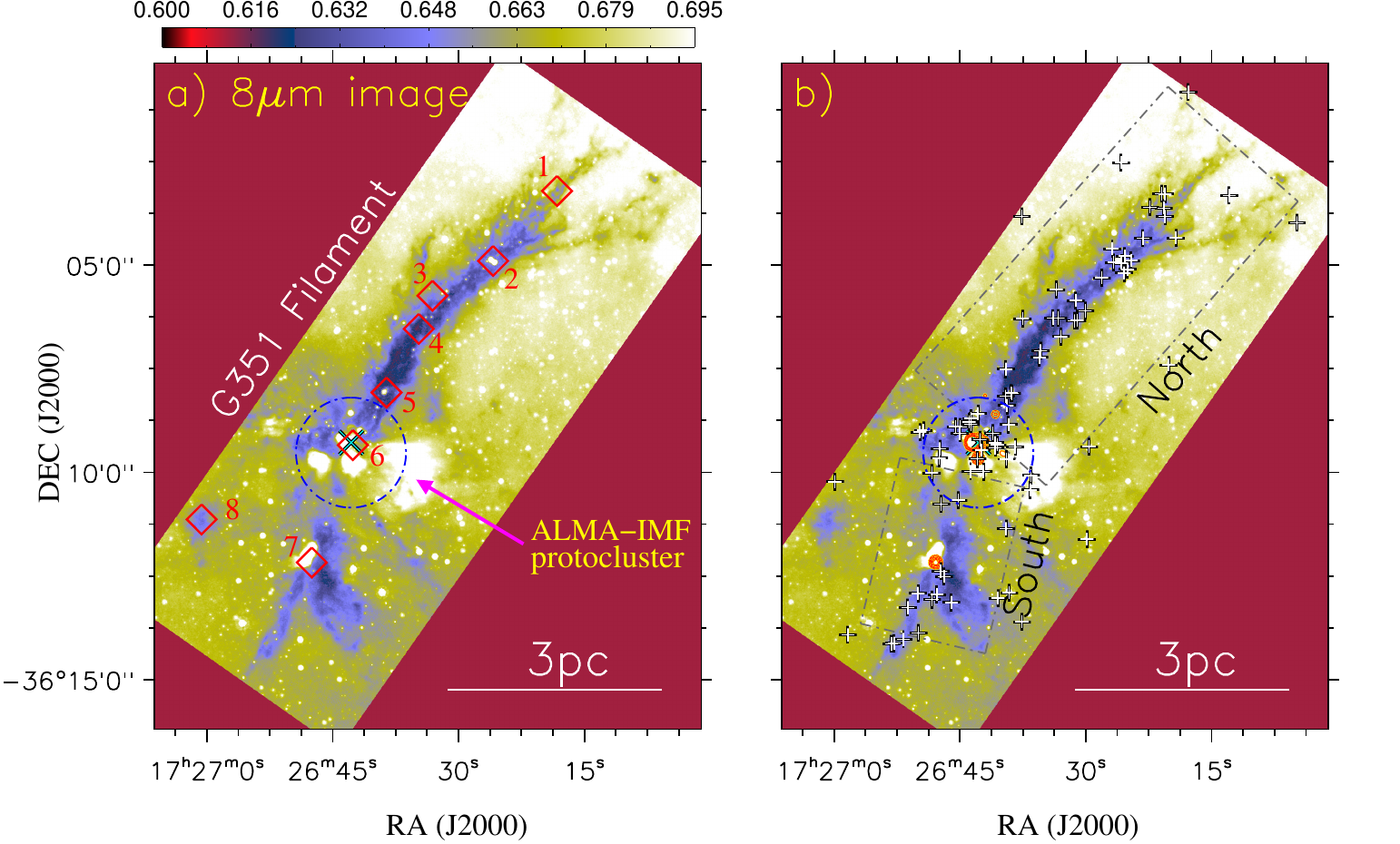}
\caption{(a) Spitzer 8~$\mu$m image of the G351 filament. The pixel intensities ($I$ in MJy~sr$^{-1}$) were transformed using an asinh–log$_{10}$ composite scaling, i.e., $I^\prime = \log_{10}[\mathrm{asinh}(I)]$, to improve contrast between faint and bright structures. 
The cross symbol (i.e., $\times$) indicates the position of IRAS~17233--3606 \citep{Beichman1988iras}.
The diamond symbols indicate the positions of the ATLASGAL clumps \citep{Atlasgal}, and the dot--dashed circle marks the area covered by ALMA-IMF survey \citep{Sandoval-Garrido_2025AA}. (b) SMGPS 1.3~GHz radio continuum contours (at 0.4, 1.2, 3.0, 6.0, and 10.0~mJy~beam$^{-1}$) are overlaid on Spitzer 8~$\mu$m image. The plus symbols (i.e., $+$) indicate the positions of YSOs reported in \citet{Reyes-Reyes_2024MNRAS}. The filament is divided into two parts, G351--North and G351--South, each is outlined by dot--dashed rectangles. The dot--dashed circle and the cross symbol are identical to those shown in panel~(a). A scale bar of 3~pc corresponding to a distance of 2~kpc is shown in both panels.}
\label{G351_Spitzer_map}
\end{figure*}

In Figure~\ref{G351_Spitzer_map}a, Spitzer 8~$\mu$m image reveals the overall morphology of G351, with the locations of the ATLASGAL 870~$\mu$m continuum clumps indicated by diamond symbols. The physical properties of these clumps are listed in Table~\ref{tab_atlasgal_G351}. Their velocities, total flux densities ($F_{\nu}$), dust temperatures ($T_{\mathrm{d}}$), and effective radii ($R_{\mathrm{eff}}$) are adopted from \citet{Atlasgal}. The effective radii reported in Table~\ref{tab_atlasgal_G351} have been rescaled to the adopted distance of 2~kpc. 
For clumps~2 and~7, where $T_{\mathrm{d}}$ estimates are not available in \citet{Atlasgal}, we adopt the average temperature within their effective radii derived from the Herschel $T_{\mathrm{d}}$ map \citep[][]{marsh_2015,marsh_2017}. The masses of these clumps are estimated based on their $F_\nu$ and $T_{\mathrm d}$, as
\begin{equation}
M= \frac{F_\nu~d^2~R_t}{B_{(\nu,T_{\mathrm d})}~k_\nu},
\label{eq-mass}
\end{equation}
where $B_{\nu}(T_{\mathrm d})$ is the Planck function, $R_{\mathrm t} = 100$ is the gas-to-dust mass ratio, and $\kappa_{\nu} = 1.85~\mathrm{cm^{2}\,g^{-1}}$ is the dust absorption coefficient \citep[]{Atlasgal}. The masses are calculated using $d = 2$\,kpc.

The ATLASGAL clumps 1--7 along the filament G351 have similar velocities, i.e., from $-3.6$ to $-1.6$ km~s$^{-1}$, confirming that the filament is a single physical entity. A visual inspection of Spitzer 8~$\mu$m image and the spatial distribution of ATLASGAL clumps reveals the curved structure of G351. This curvature is part of a larger-scale molecular gas distribution exhibiting a semi-circular, arc-like morphology, as traced by the Planck$+$ATLASGAL 870~$\mu$m continuum and the ThrUMMS $^{12}$CO(1--0) integrated-intensity (moment--0: M$0 = \int I_v \, dv$, where $I_v$ is the intensity at velocity $v$) maps in Figure~\ref{large_G351}. The curved morphology of G351 may be linked to large-scale processes \citep{Zavagno2023AA}, but our analysis does not reveal compelling evidence for any particular triggering mechanism (see Appendix~\ref{g351_large_scale}).

\begin{table*}
	\centering
	\caption{Physical properties of the ATLASGAL clumps associated with G351.}
	\begin{tabular}{ccccccccc}
		\hline \hline
		ID &      {\it l} &      {\it b} &     {\it v} & $F_{\nu}$&        $R_{\rm{eff}}$ &       $T_{\mathrm{d}}$ &  log($M$ [{\Msolar}]) & $M_{\rm *}^{\rm min}$\\
		&        (deg) &        (deg) &    ({\kps}) & (Jy)&                  (pc) & (K) &              & ({\Msolar})     \\
		\hline
		1 & 351.813 & $-$0.412 & $-$3.0 &   3.49& 0.096 & 13.5& 2.16 &  3.7/5.1\\
		2 & 351.804 & $-$0.449 & $-$1.6 &  35.45& 0.660 & 18.3& 2.95 & 14.7/19.7\\
		3 & 351.806 & $-$0.477 & $-$3.4 &   2.51& 0.096 & 14.4& 1.97 &  2.7/3.6\\
		4 & 351.798 & $-$0.489 & $-$3.6 &   5.06& 0.096 & 15.0& 2.24 &  4.3/5.9\\
		5 & 351.784 & $-$0.514 & $-$2.5 &  57.15& 0.610 & 25.6& 2.95 & 14.6/19.6\\
		6 & 351.774 & $-$0.537 & $-$2.7 & 162.82& 0.552 & 29.9& 3.31 & 26.7/35.0\\
		7 & 351.744 & $-$0.577 & $-$2.7 &  48.82& 0.824 & 19.3& 3.06 & 17.5/23.3\\
		8 & 351.783 & $-$0.604 & $-$6.0 &   2.94& 0.233 & 12.4& 2.15 &  3.7/5.0\\
		\hline \hline
	\end{tabular}
	\label{tab_atlasgal_G351}
\end{table*}

\begin{figure*}
	\centering
	\includegraphics[width= 0.6\textwidth]{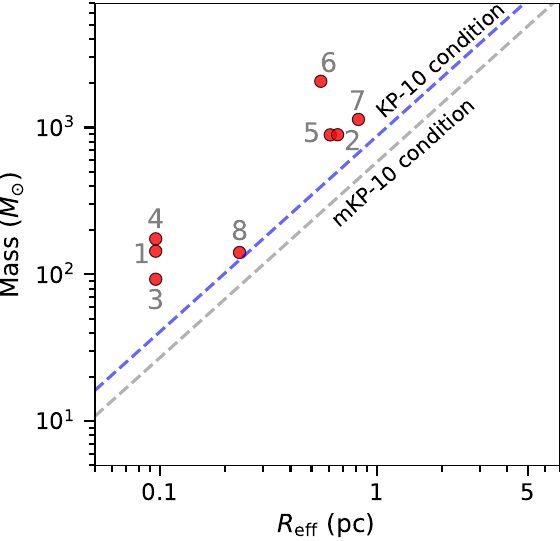}
	\caption{Mass versus effective radius plot for the ATLASGAL clumps. The blue dashed line marks the KP-10 threshold for MSF, while the gray dashed line represents the modified KP-10 (i.e., mKP-10) threshold.} 
	\label{atlasgal_plot}
\end{figure*}

The overlay of the positions of YSOs on Spitzer image (see the plus symbols in Figure~\ref{G351_Spitzer_map}b) shows that the entire filamentary cloud is active in star formation. These YSOs, reported by \citet{Reyes-Reyes_2024MNRAS}, were identified using GLIMPSE photometric data and by incorporating sources from earlier studies \citep{Chen_2013ApJS,Marton_2019MNRAS,Kuhn_2021ApJS}. 
To assess the MSF potential of G351, we compared the masses and sizes of the ATLASGAL clumps against the empirical mass–size threshold \citep[][KP-10]{Kauffmann_2010ApJ}, given by
\begin{equation}
\label{eq_KP10}
M(R_\mathrm{eff}) > 870\,M_{\odot} \left(\frac{R_\mathrm{eff}}{1\,\mathrm{pc}}\right)^{1.33},
\end{equation}
where $M$ and $R_\mathrm{eff}$ are the mass and effective radii of the clumps. In Figure~\ref{atlasgal_plot}, these clumps are compared with KP-10 threshold for MSF.
In order to account for the dust opacity adopted in the ATLASGAL survey, \citet{Atlasgal} modified the criterion to  
$M(R_\mathrm{eff}) > 580~{M_\odot}\,(R_\mathrm{eff}/\mathrm{pc})^{1.33}$. Notably, Figure~\ref{atlasgal_plot} shows that all the ATLASGAL clumps remain above the modified KP-10 threshold for MSF.
In addition, the minimum mass of an expected massive star ($M_{\rm *}^{\rm min}$) from these clumps is estimated using the relation proposed by \citet[][]{Sanhueza_2017ApJ}:
\begin{equation}
M_{\rm *}^{\rm min} = \left(\frac{0.3}{\epsilon}\frac{17.3}{M} + 1.5\times 10^{-3}\right)^{-0.77},
\label{eq_M_min}
\end{equation}
where $\epsilon$ denotes the SFE, and both $M_{\rm *}^{\rm min}$ and $M$ are expressed in units of $M_{\odot}$. This relation is derived using the IMF of \citet{Kroupa2001MNRAS} for a stellar mass range of 0.08--150\,{\Msolar}. 
Using $\epsilon = 0.2$/$0.3$ \citep[see][]{Wells_2022MNRAS} in Equation~\ref{eq_M_min}, we calculated $M_{\rm *}^{\rm min}$ for the ATLASGAL clumps, with the results listed in Table~\ref{tab_atlasgal_G351}. 
The estimated $M_{\rm *}^{\rm min}$ values for clumps~2, 5, 6, and 7 suggest that massive stars heavier than 14\,{\Msolar} could form in these clumps. In Figure~\ref{G351_Spitzer_map}b, the red contours present SMGPS 1.3 GHz radio continuum emission. The detection of the radio continuum emission toward G351 indicates the presence of ionized gas, likely produced by embedded massive star(s). Therefore, the radio continuum emission detected exclusively toward clumps~6 and 7 strongly indicates ongoing MSF. 

\subsection{Filamentary Substructures and parsec-scale HFSs in G351} \label{sec_frag_G351}
N$_2$H$^{+}$(1–0) is a well-established tracer of quiescent, dense gas, with a critical density of $\sim1.6\times10^{5}$ cm$^{-3}$ at a kinetic temperature of 20 K \citep{Chira_2014MNRAS}, consistent with the average temperature of ATLASGAL clumps (see Table~\ref{tab_atlasgal_G351}). This makes it a valuable probe of the initial conditions of star formation \citep[see][]{Gutierrez_2024AA,Salinas_2025arXiv}. Hence, given the availability of N$_2$H$^{+}$(1–0) data, we focus our analysis on the G351--North and G351--South regions. These regions are highlighted using dot--dashed rectangles in Figure~\ref{G351_Spitzer_map}b. 

\begin{figure*}
\centering
\includegraphics[width=0.75\textwidth]{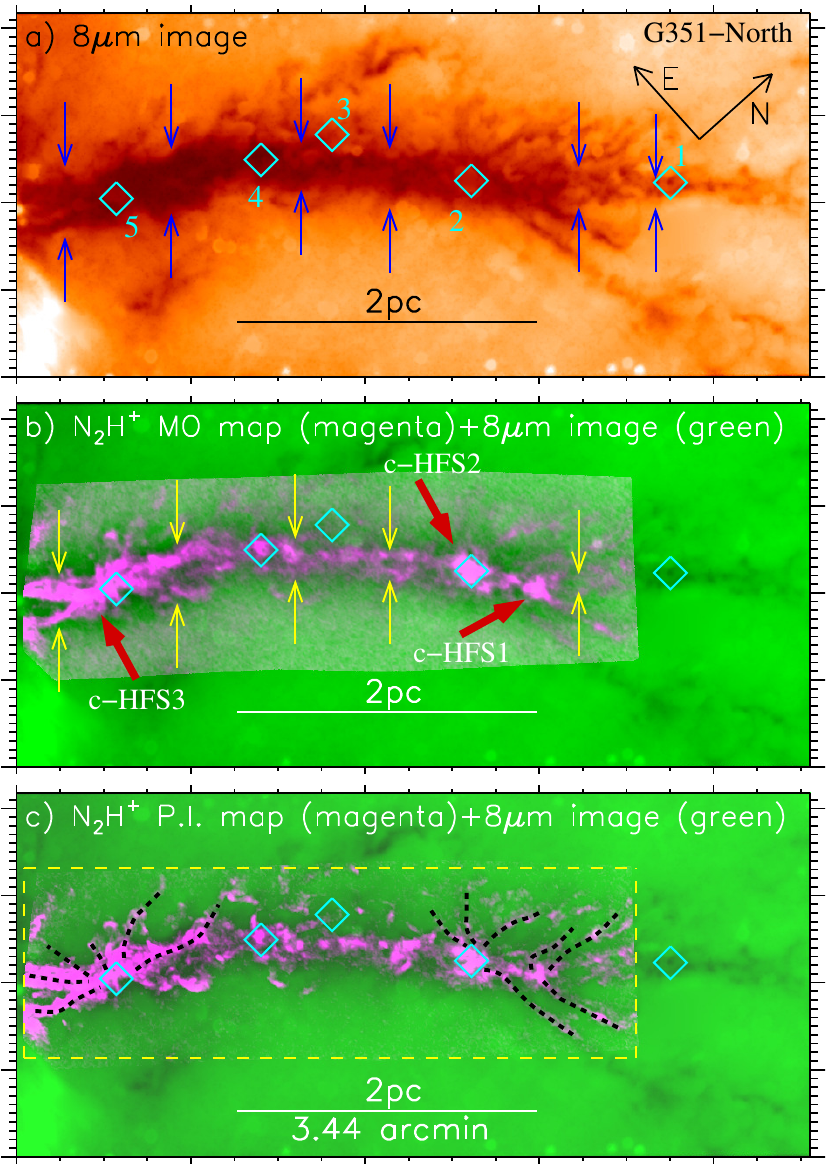}
\caption{(a) Spitzer 8~$\mu$m image of G351-North after removing bright emission features using \textit{getsf} \citep{Men'shchikov_2022}, corresponding to the rectangular area outlined in Figure~\ref{G351_Spitzer_map}b. The image is displayed over the range 0.58–0.71 after applying an asinh–log$_{10}$ composite scaling to the pixel intensities. 
The pairs of arrows indicate the presence of elongated substructures along G351--North. 
(b) Two-color composite image, where magenta represents ALMA N$_2$H$^{+}$(1--0) integrated intensity (moment-0/M0) map for velocity range of [$-$6.0, 0.6] km s$^{-1}$, and green corresponds to Spitzer 8~$\mu$m emission. 
The M0 map is shown on a linear scale covering the range $-$0.1 to 0.16~Jy~beam$^{-1}$~km~s$^{-1}$. The pairs of yellow arrows highlight substructures visually identified in the N$_2$H$^{+}$ M0 map, while three thick red arrows mark the positions of parsec-scale c-HFSs. 
(c) Same as panel (b), except that magenta represents N$_2$H$^{+}$ peak-intensity (P.I.) map. The P.I. map is displayed on a linear scale ranging from 0 to 0.11~Jy~beam$^{-1}$. The parsec-scale filaments are indicated by black dashed lines. The yellow dashed rectangle indicates the area shown in Figure~\ref{G351_North_moments}. The diamond symbols in each panel are the same as those in Figure~\ref{G351_Spitzer_map}a.}
\label{G351_North}
\end{figure*}

Figure~\ref{G351_North}a presents a zoomed-in view of G351--North using Spitzer 8~$\mu$m image. For improved visibility of the infrared-dark filamentary structure and its substructures, bright emission features, including both point sources and extended emission, are removed from the Spitzer 8~$\mu$m image using \textit{getsf} \citep{Men'shchikov_2022}. The \textit{getsf} algorithm is designed for the extraction of sources and filaments in astronomical images by separating their structural components. In this work, we used this algorithm to subtract bright emission features with sizes up to 50$^{\prime\prime}$. This upper limit was determined through visual inspection of the Spitzer 8~$\mu$m data in our region of interest. The resulting background image after source extraction (i.e., removal of bright emission features) provides a much cleaner representation of the filamentary morphology, with pairs of arrows highlighting elongated substructures along the spine of G351--North (see Figure~\ref{G351_North}a).
As ALMA N$_2$H$^{+}$(1–0) data have a resolution comparable to that of Spitzer image (i.e., $\sim2^{\prime\prime}$), the same substructures are also visible in the N$_2$H$^{+}$(1–0) moment-0 map for velocity range of [$-$6.0, 0.6] km s$^{-1}$. This is illustrated in the two-color composite image in Figure~\ref{G351_North}b, where Spitzer image and N$_2$H$^{+}$ moment-0 map are shown in green and magenta, respectively. 
The presence of elongated substructures along the spines of massive filamentary clouds is also supported by studies of  L1495/B213 complex in Taurus, the Orion Integral Filament, the IC~5146 dark streamer, and IRDC~G11.11$-$0.12 \citep[see][]{Hacar_2013AA,Hacar_2018AA,Dewangan_2023,Dewangan_2024MNRAS}.

In addition, several parsec-scale filaments are observed to converge toward the dense gas concentration along the spine of G351--North. In Figure~\ref{G351_North}c, these parsec-scale filaments are prominently traced in the N$_2$H$^{+}$(1–0) peak-intensity map and are marked with cyan dashed lines. As multiple parsec-scale filaments appear to connect at common junctions, these configurations can be considered candidate HFSs (i.e., c-HFSs). We identify three such parsec-scale c-HFSs in G351–North (see thick red arrows in Figure~\ref{G351_North}b), and notably, ATLASGAL clumps 2 and 5 are located at the hubs of c-HFS2 and c-HFS3, respectively. 
A similar analysis of G351--South using the Spitzer 8 $\mu$m image and N$_2$H$^+$(1--0) data is presented in Figure~\ref{G351_South}, revealing that ATLASGAL clump~7 is located at the junction of several parsec-scale filaments. This system represents a new parsec-scale candidate HFS in G351 and is designated as c-HFS4. 
The detailed visualizations of the N$_2$H$^+$(1--0) emission toward G351--North and G351--South are presented in Figures~\ref{channel_north} and~\ref{channel_south}, respectively, using moment-0 maps integrated over narrow velocity intervals.

It is important to note that G351 hosts a HFS connected to ALMA-IMF protocluster \citep[see Figure 2 in][]{Sandoval-Garrido_2025AA}, which is not the focus of this work. Altogether, G351 appears to host multiple parsec-scale HFSs, a configuration that has not been previously reported in the literature.
Similar examples of massive filamentary clouds hosting parsec-scale HFSs have been reported in several recent studies, including IRDC G333.73$+$0.37, IRDC G11.11$-$0.12, and the W33 complex \citep{Dewangan_2022MNRAS, Dewangan_2024MNRAS, Dewangan_2025_W33}. These studies were primarily based on infrared-dark features observed in Spitzer 8~$\mu$m images. 
In contrast, the present work goes beyond infrared imaging by utilizing millimeter-wavelength molecular line data to identify such parsec-scale HFSs. Similarly, \citet{Anderson_2026} investigated several parsec-scale HFSs using Spitzer 8~$\mu$m image and ALMA N$_2$H$^+$(1--0) data.

\subsection{Kinematics of G351--North and G351--South from ALMA N$_2$H$^{+}$(1–0) Observations} 
\label{kin_G351}
The N$_2$H$^{+}$(1–0) moment--1 (M1 $= \int v\, I_v \, dv/\int I_v \, dv$) map shown in Figure~\ref{G351_North_moments}a presents the intensity-weighted velocity distribution of G351–North. The map reveals velocity variations of $\sim$2~km~s$^{-1}$ across the substructures of G351-North, as well as among the connected parsec-scale filaments. 
The peak--velocity map shown in Figure~\ref{G351_North_moments}b, corresponding to the P.I. map in Figure~\ref{G351_North}c, demonstrates that both the substructures and parsec-scale filaments are velocity-coherent features. 
To examine the star-forming activity of these substructures and parsec-scale filaments in detail, the peak-velocity map is overlaid with the positions of YSOs and the corresponding YSO surface-density contours at levels of 25, 40, 60, 80, 100, 150, and 200~YSOs~pc$^{-2}$ to highlight their spatial clustering. The YSO surface density is estimated using the nearest--neighbour (NN) method \citep{Casertano_1985,Bressert_2010}, defined as
\begin{equation}
\label{surface_density}
\Sigma = \frac{\mathcal{N}-1}{\pi r_\mathcal{N}^2},
\end{equation}
where $r_\mathcal{N}$ is the sky-projected distance to the $\mathcal{N}^{\mathrm{th}}$ nearest neighbour. The analysis is performed by dividing the sky plane (i.e., RA: $17^\mathrm{h} 25^\mathrm{m} 59.9076^\mathrm{s}$ to $17^\mathrm{h} 27^\mathrm{m} 23.7653^\mathrm{s}$ and Dec: $-36^\circ 15' 22.509''$ to $-36^\circ 00' 39.780''$), into a $200 \times 200$ grid and adopting $\mathcal{N} = 5$. Further details of NN technique can be found in \citet{Maity_2023MNRAS}. 
Both the filamentary substructures and the parsec-scale filaments exhibit ongoing star formation, with YSOs preferentially concentrated near the convergence zones of the substructures and the hubs of the c-HFSs.
Interestingly, the velocity FWHM map, shown in Figure~\ref{G351_North_moments}c, reveals enhanced velocity dispersion toward the active star-forming regions. The velocity FWHM is calculated as $2.355 \times \sqrt{\int (v - \mathrm{M1})^2 I_v\, dv / \int I_v\, dv}$. 
In Figure~\ref{G351_North_moments}d, the N$_2$H$^{+}$(1--0) position--velocity diagram further reveals at least two distinct velocity components along the length of G351--North, as indicated by the red and cyan arrows. 
The spatial coexistence of these velocity components suggests that their convergence and possible interaction may contribute to the enhanced velocity dispersion observed toward the active star-forming regions.

It is important to note that moment-based analysis may not accurately represent the true gas kinematics when multiple velocity components are present (see Appendix~B in \citealt{Anderson_2026}). We therefore performed multi-component Gaussian fitting using {\tt SCOUSEPY}\footnote{\url{https://scousepy.readthedocs.io/en/latest/index.html}} \citep{henshaw_2016,henshaw_2019} on the the N$_2$H$^{+}$(1--0) isolated component over the velocity range of [$-6.0$, $0.6$] km~s$^{-1}$. 
In this analysis, we set the dimensions of the spectral averaging areas (SAAs) to $20$ pixels $\times$ $20$ pixels. The SAAs were positioned throughout the map to cover regions with emission levels above $5\sigma_{\mathrm{rms}}$, where $\sigma_{\mathrm{rms}} \sim8$~mJy~beam$^{-1}$. Next, {\tt SCOUSEPY} was used to fit the average spectrum of each SAA with one or more Gaussian components. The resulting best-fit parameters were then used as initial guesses for fitting the spectra at individual pixels within each SAA. 
Finally, the centroid velocities of the fitted Gaussian components are displayed in position–position–velocity (PPV; RA–Dec–{\it v}) space in Figure~\ref{G351_North_PPV}. We considered only Gaussian components with amplitudes above the $3\sigma_{\mathrm{rms}}$ threshold. The number of Gaussian components ($N_{\mathrm{comb}}$) at each pixel is shown in the RA–Dec plane of Figure~\ref{G351_North_PPV}, with the c-HFSs indicated by blue lines. The PPV diagram reveals distinct velocity components along the length of G351--North, with a larger number of $N_{\mathrm{comb}}$ detected toward the hubs of the c-HFSs, as shown in the $N_{\mathrm{comb}}$ map. 
The centroid velocities projected onto the RA--Dec plane are shown at the top of Figure~\ref{G351_North_PPV}, highlighting the intertwined nature of the two velocity substructures along G351--North.

A similar analysis was performed for G351--South, with the results presented in Figure~\ref{G351_South_moments}. Panels~\ref{G351_South_moments}a, \ref{G351_South_moments}b, and \ref{G351_South_moments}c show the N$_2$H$^{+}$(1–0) moment-1, peak-velocity, and velocity FWHM maps, respectively. The moment-1 and peak-velocity maps reveal the velocity-coherent nature of the elongated gaseous structures observed in the moment-0 and peak-intensity maps shown in Figure~\ref{G351_South}. The detection of several YSOs toward G351--South indicates that the filaments are active sites of star formation, while the presence of the {\htwo} region at the hub of c-HFS4 signifies ongoing MSF activity. 
In Figure~\ref{G351_South_moments}d, the N$_2$H$^{+}$(1–0) PPV plot also reveals distincy velocity components and $N_{\mathrm{comb}}$ map in RA-Dec plane shows more velocity compoents toward the hub of c-HFS4 which hosts the {\htwo} region. The projection of the centroid velocities onto the RA--Dec plane at the top of the figure further shows that the massive star-forming hub is located near the junction of distinct velocity components.

\subsection{Kinematic Properties of parsec-scale c-HFSs} \label{HFS-properties}

In Figure~\ref{G351-HFS-properties}, zoomed-in views of the parsec-scale c-HFSs in G351--North and G351--South (i.e., c-HFS1, c-HFS2, c-HFS3, and c-HFS4) are shown in the left-hand panels using N$_2$H$^{+}$(1--0) peak-intensity map. We estimated the radial profiles of the average number of Gaussian components (i.e., $\overline{N}_{\mathrm{comp}}$) for these c-HFSs, moving outward from the central hub. The results are presented in the right-hand panels of Figure~\ref{G351-HFS-properties}. Interestingly, $\overline{N}_{\mathrm{comp}}$ decreases with increasing distance from the central hub across all c-HFSs, indicating greater kinematic complexity in the hub regions than in the connecting filamentary regions. Similar radial profiles of $\overline{N}_{\mathrm{comp}}$ for several parsec-scale HFSs have also been reported in  \citet{Anderson_2026}.

Furthermore, the velocity dispersions and centroid velocities of the Gaussian components provide important insights into the internal kinematics of the HFSs \citep[e.g.,][]{Rigby_2024MNRAS,Anderson_2026}. Hence, to characterize the internal kinematics of the c-HFSs, we estimated weighted mean dispersion at each pixel, as 
\begin{equation}
	\label{eq:sigline}
	\sigma_\mathrm{} = {
		\frac{\sum_i^{N_\mathrm{comp}} w_i \sigma_i}
		{\sum_i^{N_\mathrm{comp}} w_i}}
\end{equation}
where $\sigma_i$ and $w_i$ are the velocity dispersion and integrated intensity of the $i$-th Gaussian component, respectively. Figure~\ref{G351-HFS-properties-kin}a shows the radial profile of median $\sigma$ (i.e., $\sigma_\mathrm{median}$) for the c-HFSs. Overall, a decreasing trend in the $\sigma_\mathrm{median}$ profiles is observed across all c-HFSs with increasing distance from the hub.

The overall kinetic energy at each pixel can be characterized by a single measure of the total velocity dispersion, $\sigma^\mathrm{kin}$, as described in \citet{Rigby_2024MNRAS,Anderson_2026}:
\begin{equation}
	\label{eq:sigkin}
	\sigma^\mathrm{kin} = \sqrt{
		\frac{\sum_i^{N_\mathrm{comp}} w_i [(v_i - \bar{v})^2 + \sigma_i^2]}
		{\sum_i^{N_\mathrm{comp}} w_i}}
\end{equation}
where $\bar{v}$ represents the mean velocity of each c-HFS. To obtain this quantity, we first calculated the intensity-weighted mean velocity at each pixel by replacing $\sigma_i$ with $v_i$ in Equation~\ref{eq:sigline}. The intensity-weighted mean velocity values were subsequently averaged over the outermost circular region of each c-HFS, as indicated in Figure~\ref{G351-HFS-properties}. The estimated $\bar{v}$ for c-HFS1, c-HFS2, c-HFS3, and c-HFS4 are $-2.10$, $-2.41$, $-2.84$, and $-3.35$~km~s$^{-1}$, respectively. The radial profiles of the median $\sigma^\mathrm{kin}$ (i.e., $\sigma^\mathrm{kin}_\mathrm{median}$) for the c-HFSs are presented in Figure~\ref{G351-HFS-properties-kin}b. While $\sigma^\mathrm{kin}_\mathrm{median}$ decreases with increasing distance from the hub in c-HFS1, c-HFS2, and c-HFS4, c-HFS3 is an exception to this overall trend. 
Figure~\ref{G351-HFS-properties-kin}c shows the radial profiles of $\sigma^\mathrm{kin}_\mathrm{median}/\sigma_\mathrm{median}$ for the c-HFSs, all of which exhibit an overall increasing trend from the hub toward the connecting filaments. Similar results have been reported by \citet{Anderson_2026}.

\section{Discussion} \label{Discussion_G351}
Using multi-wavelength data sets, we investigated the physical and kinematic properties of G351. In this section, we discuss the implications of our findings in the context of filamentary cloud structure and star formation.

\subsection{Physical Stability of the G351 Filament} \label{stability_G351}
As mentioned in Section~\ref{sec_intro_G351}, filaments are often idealized as isolated cylindrical structures in order to estimate their line-mass and compare it with the critical value to assess gravitational instability. Earlier, \citet{Reyes-Reyes_2024MNRAS} estimated the average line-mass of G351 as $\sim1600\,${\Msolar}\,pc$^{-1}$\,$(w_\mathrm{fil}/{\rm pc})^{0.62}$, where $w_\mathrm{fil}$ is the filament width. For $w_\mathrm{fil} =$ 0.63~pc \citep{Reyes-Reyes_2024MNRAS}, the line-mass of G351 is $\sim1200\,${\Msolar}\,pc$^{-1}$. This value is significantly higher than the thermal critical line-mass \citep{Stod_1963AcA,Ostriker_1964ApJ,Hacar_2023ASPC}, given by 
\begin{equation}
(M/L)_\mathrm{ther}\simeq 16.6\, M_{\odot}\,\mathrm{pc}^{-1} \left(\frac{T_{\rm kin}}{10\,\mathrm{K}}\right),
\end{equation}
even for a kinetic temperature ($T_{\rm kin}$) of 30~K, 
adopting the maximum temperature of the ATLASGAL clumps for the filament 
(see Table~\ref{tab_atlasgal_G351}). 
Hence, G351 is thermally supercritical, indicating that thermal pressure alone is insufficient to prevent gravitational collapse. 
However, G351 contains a large gas mass ($\sim$1.02 $\times$ 10$^4$~{\Msolar} within 11~pc$^2$), while its star formation activity remains low \citep[][]{Reyes-Reyes_2024MNRAS,Sandoval-Garrido_2025AA}. This suggests that other stabilizing influences, such as magnetic fields and turbulence, may inhibit its gravitational collapse, consistent with previous studies demonstrating their role in regulating filament stability against gravitational collapse \citep[e.g.,][]{Fiege_2000MNRAS,Tomisaka_2014ApJ,Henshaw_2014MNRAS,inoue18,Jadhav_2025ApJ}.

Recently, using SOFIA/HAWC$+$ 214~$\mu$m polarization observations \citep{Harper_2018JAI}, \citet{Jadhav_2026MNRAS} showed that the magnetic field orientations in G351 are predominantly perpendicular to the filament’s major axis. Using the Davis--Chandrasekhar--Fermi method \citep{Davis_1951PhRv,Chandrasekhar_1953ApJ}, they estimated a magnetic field strength ($B_{\rm fil}$) of $\sim 150~\mu$G toward G351. 
The contribution of a magnetic field perpendicular to the filament’s major axis to its critical line-mass can be estimated following \citet{Tomisaka_2014ApJ,inoue18}, as
\begin{equation}
\label{line-mass-mag}
(M/L)_{\mathrm{mag}} \simeq 67\,M_{\odot}\,\mathrm{pc}^{-1} \left(\frac{B_{\rm fil}}{300\,\mu\mathrm{G}}\right) \left(\frac{w_{\rm fil}}{0.1\,\mathrm{pc}}\right).
\end{equation}
Using $B_{\rm fil} = 150\,\mu$G and $w_{\rm fil} = 0.6$~pc in Equation~\ref{line-mass-mag}, we estimate $(M/L)_\mathrm{mag} \approx 201\,M_{\odot}\,\mathrm{pc}^{-1}$ for G351. 
This indicates that although the magnetic field provides more support than thermal pressure, their combined contribution is still lower than the observed filament line-mass by a factor of a few. Next, to investigate the effect of turbulence on the stability of G351, we estimate the critical line-mass by accounting for both thermal and non-thermal support. The critical line-mass is calculated using the average observed velocity dispersion of the filament ($\sigma^{\rm avg}_{\rm fil}$) in the following expression \citep{Arzoumanian_2013AA,Henshaw_2014MNRAS,Hacar_2023ASPC,Pillsworth2024MNRAS}:
\begin{equation}
\label{line-mass-th+nonth}
(M/L)_{\mathrm{ther\,+\,tur}} \simeq 465\,M_{\odot}\,\mathrm{pc}^{-1}
\left(\frac{\sigma^{\rm avg}_{\rm fil}}{1\,\mathrm{km\,s}^{-1}}\right)^2.
\end{equation}
Using C$^{18}$O(2–1) observations of G351 obtained with the APEX radio telescope \citep{Gusten_2006AA}, \citet{Ryabukhina_2021MNRAS} reported an average linewidth of 2.5 km~s$^{-1}$ (corresponding to $\sigma^{\rm avg}_{\rm fil} \approx 1.06$ km~s$^{-1}$) across the entire filament. Adopting this value in Equation~\ref{line-mass-th+nonth}, we estimate $(M/L)_{\mathrm{ther\,+\,tur}} \approx 522\,M_{\odot}\,\mathrm{pc}^{-1}$. This result indicates that turbulence provides significant support against gravitational collapse and, consequently, plays a major role in determining the dynamical state of the filament.

By combining thermal, turbulent, and magnetic support, we obtain a critical line-mass of $\sim723\,M_{\odot}\,\mathrm{pc}^{-1}$ for the filament. 
This estimate should be regarded as an approximate order-of-magnitude assessment. The observed line-mass exceeds this critical value, indicating that the filament is supercritical and therefore susceptible to gravitational collapse and star formation. It is important to note that the observed line-mass of the filament represents an upper limit, as it does not account for a possible inclination of the filament with respect to the plane of the sky. 
For a filament assumed to be linear and inclined by an angle $\alpha$ with respect to the plane of the sky, the true line-mass is related to the observed line-mass as \citep[][]{Reyes-Reyes_2024MNRAS}
\begin{equation}
	(M/L)_{\rm true} = (M/L)_{\rm obs}\,\cos\alpha.
\end{equation}
Therefore, under the assumption that G351 is a linear filament and adopting a possible inclination angle of $\alpha = 45^{\circ}$, its true line-mass reduces to $\sim 849\,M_{\odot}\,\mathrm{pc}^{-1}$. This adopted inclination angle is illustrative, as the true value remains unknown. When this uncertainty is taken into account, the line mass of the filament could be comparable to or slightly higher than the critical value. Therefore, depending on the inclination angle and the internal support, the filament is likely in a near-critical or marginally supercritical state and close to the onset of global gravitational collapse. The quasi-equilibrium state of G351 has also been discussed by \citep{Leurini_2019AA}. This may provide a plausible explanation for the relatively low level of star formation activity observed in the filament at its current evolutionary stage \citep[see][]{Reyes-Reyes_2024MNRAS,Sandoval-Garrido_2025AA}, despite its large and centrally concentrated gas reservoir. 
While the line-mass comparison provides a useful first-order assessment of the stability of G351, it assumes that the filament can be approximated as an isolated, cylindrical structure. In reality, mass accretion from the surrounding environment can alter the filament’s mass distribution and gravitational stability \citep[e.g.,][]{kirk_2013,Cox_2016,Shimajiri_2019AA,Hwang_2026ApJ}. Moreover, turbulence can generate density fluctuations that promote the formation of smaller-scale structures and trigger star formation, while simultaneously providing support against gravitational collapse on large scales \citep[e.g.,][]{Mac_Low_2004RvMP,Seifried_2015MNRAS, Dhandha_2024MNRAS}. The observed star formation activity in G351 may therefore reflect the interplay of these processes, which is not fully captured by the isolated-cylinder approximation.

\subsection{Origin of Intertwined Filamentary Substructures and Their Role in Star Formation in G351} \label{role_subfil_G351}
\begin{figure*}
	\centering
	\includegraphics[width= \textwidth]{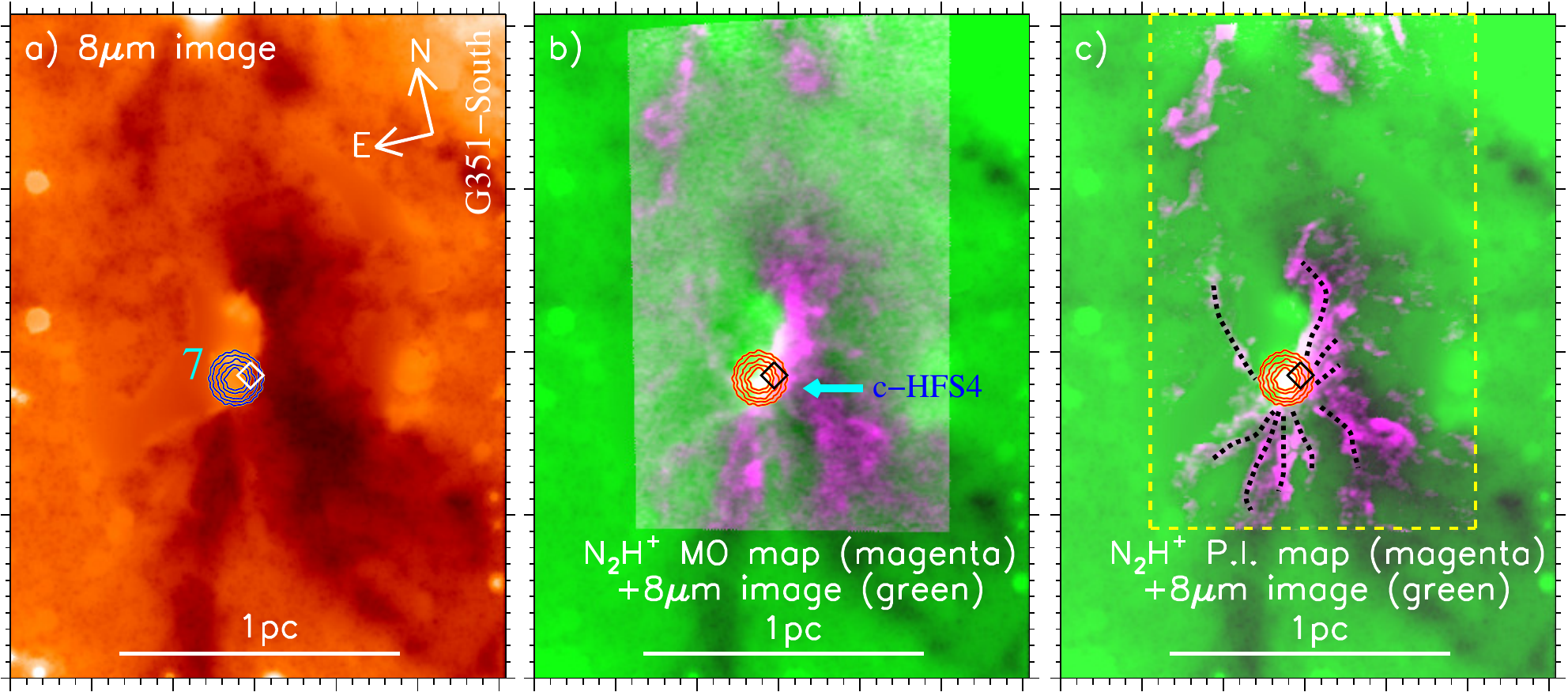}
	\caption{(a) Spitzer 8~$\mu$m image of G351–South (bright sources removed), corresponding to the rectangular area outlined in Figure~\ref{G351_Spitzer_map}b. The image is displayed over the range 0.60--0.71 with asinh–log$_{10}$ composite scaling.
		(b) A two-color composite image, where magenta represents N$_2$H$^{+}$(1--0) M0 map for velocity range of [$-$6.0, 0.6] km s$^{-1}$ on a linear scale from $-$0.1 to 0.15~Jy~beam$^{-1}$~km~s$^{-1}$, and green shows Spitzer 8~$\mu$m image. 
		The cyan thick arrow indicates the positions of a c-HFS. 
		(c) Similar to panel (b), but here magenta represents N$_2$H$^{+}$ P.I. map on a linear scale from 0.0 to 0.14~Jy~beam$^{-1}$. 
		The parsec-scale filaments are indicated by black dashed lines, and the diamond denotes the position of ATLASGAL clump~7. The contours of the SMGPS 1.3~GHz radio continuum emission are at 0.4, 1.2, 3.0, 6.0, and 10.0~mJy~beam$^{-1}$. 
	}
	\label{G351_South}
\end{figure*}

High-resolution ALMA N$_2$H$^{+}$(1--0) observations reveal the inhomogeneous gas distribution in G351. In particular, Figures~\ref{G351_North} and \ref{G351_South} show several elongated substructures in G351-North and G351-South. Similar features are predicted by smoothed particle hydrodynamic simulations, in which filaments accreting from a turbulent medium fragment into multiple elongated substructures \citep[see Figure~6 in][]{Clarke_2017MNRAS}. Simulations with and without self-gravity further suggest that the velocity field governs the formation of these substructures, while gravity primarily prevents their dispersal rather than driving their formation \citep[e.g.,][]{Clarke_2017MNRAS,inoue18}.

\begin{figure*}
	\centering
	\includegraphics[width=0.9\textwidth]{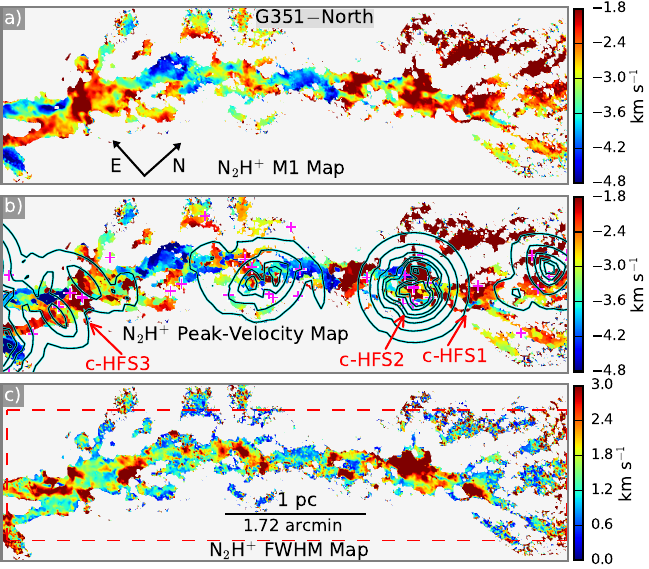}
	\hspace*{-1.3cm}\includegraphics[width=0.88\textwidth]{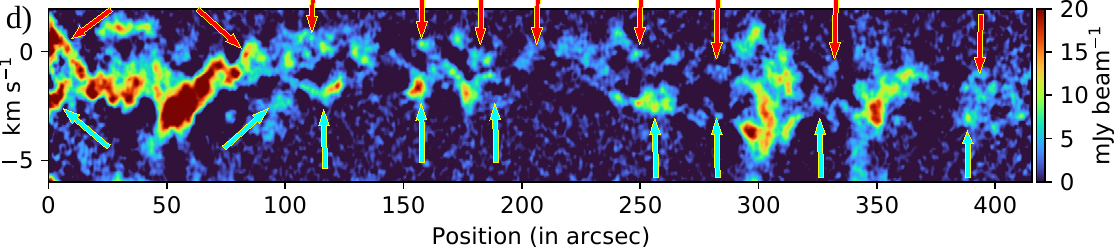}		
	\caption{(a) N$_2$H$^{+}$(1--0) intensity-weighted velocity (moment-1/M1) map of G351--North for the rectangular region shown in Figure~\ref{G351_North}c. (b) The peak-velocity map of the N$_2$H$^{+}$ emission, overlaid with the positions of YSOs shown as plus symbols. The YSO surface density contours are at the levels of [25, 40, 60, 80, 100, 150, and 200]~YSOs~pc$^{-2}$. The arrows indicate the positions of c-HFSs.
	(c) The velocity FWHM map. A scale bar of 1~pc is shown, corresponding to an angular size of $\sim$1\rlap{$^\prime$}.72. (d) Position--velocity diagram of the N$_2$H$^+$(1--0) emission extracted along the length of the rectangular region outlined by the red dashed lines in panel (c), with the emission averaged across its width. The red and cyan arrows indicate the two distinct velocity components along G351--North.}
	\label{G351_North_moments}
\end{figure*}

\begin{figure*}
	\centering
	\includegraphics[width=\textwidth, trim=0.1cm 2.9cm 2.7cm 3.9cm, clip]{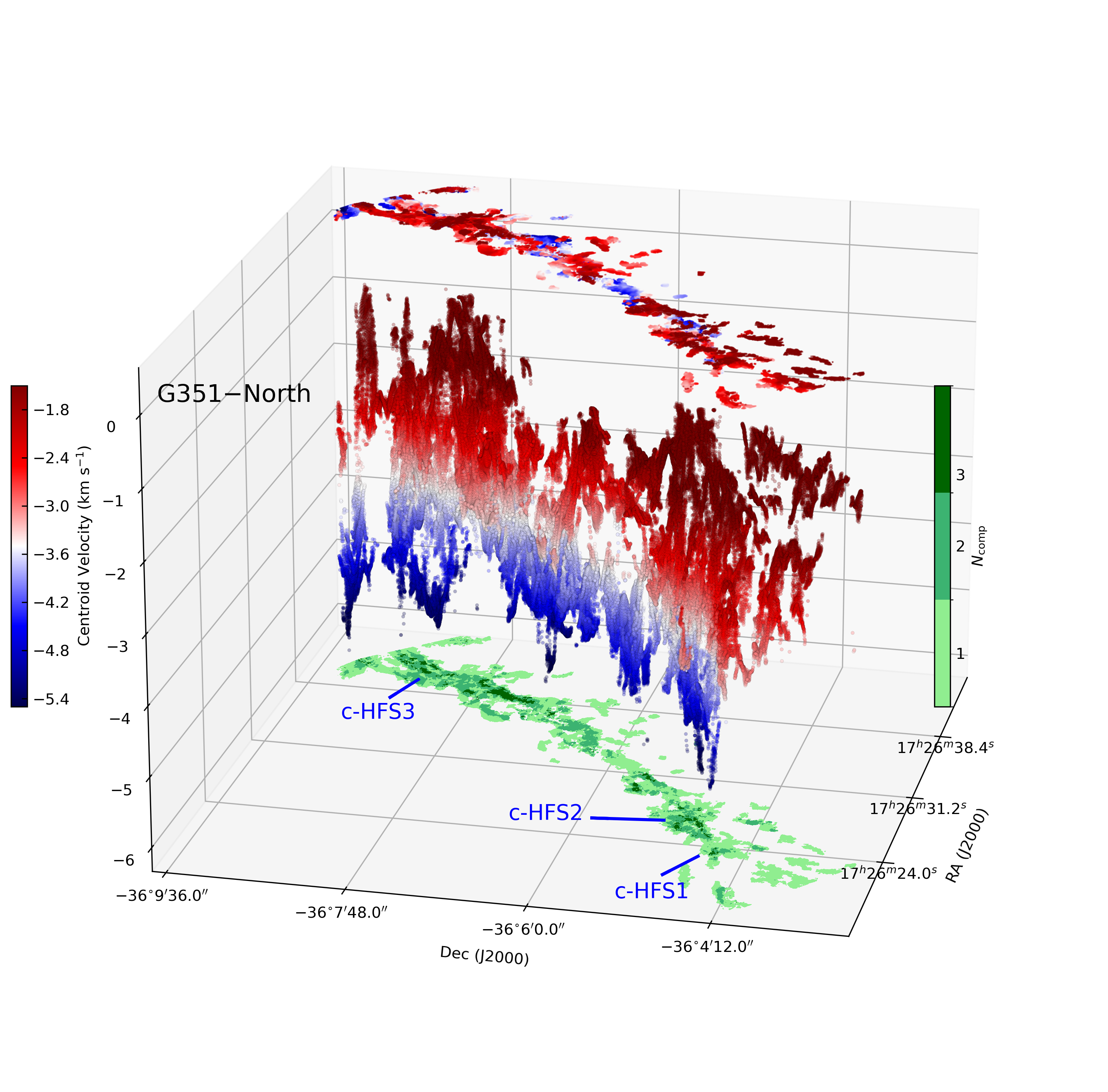}
	\caption{N$_2$H$^{+}$(1--0) position--position--velocity (PPV) diagram of G351--North. The circles represent the centroid velocities of the Gaussian components identified at each pixel. The RA--Dec plane at the bottom shows the number of Gaussian components, with blue lines indicating the positions of the c-HFSs (i.e., c-HFS1, c-HFS2, and c-HFS3), while the ceiling shows the centroid velocities projected onto the RA--Dec plane.}
	\label{G351_North_PPV}
\end{figure*}

\begin{figure*}
	\centering
	\includegraphics[width= \textwidth]{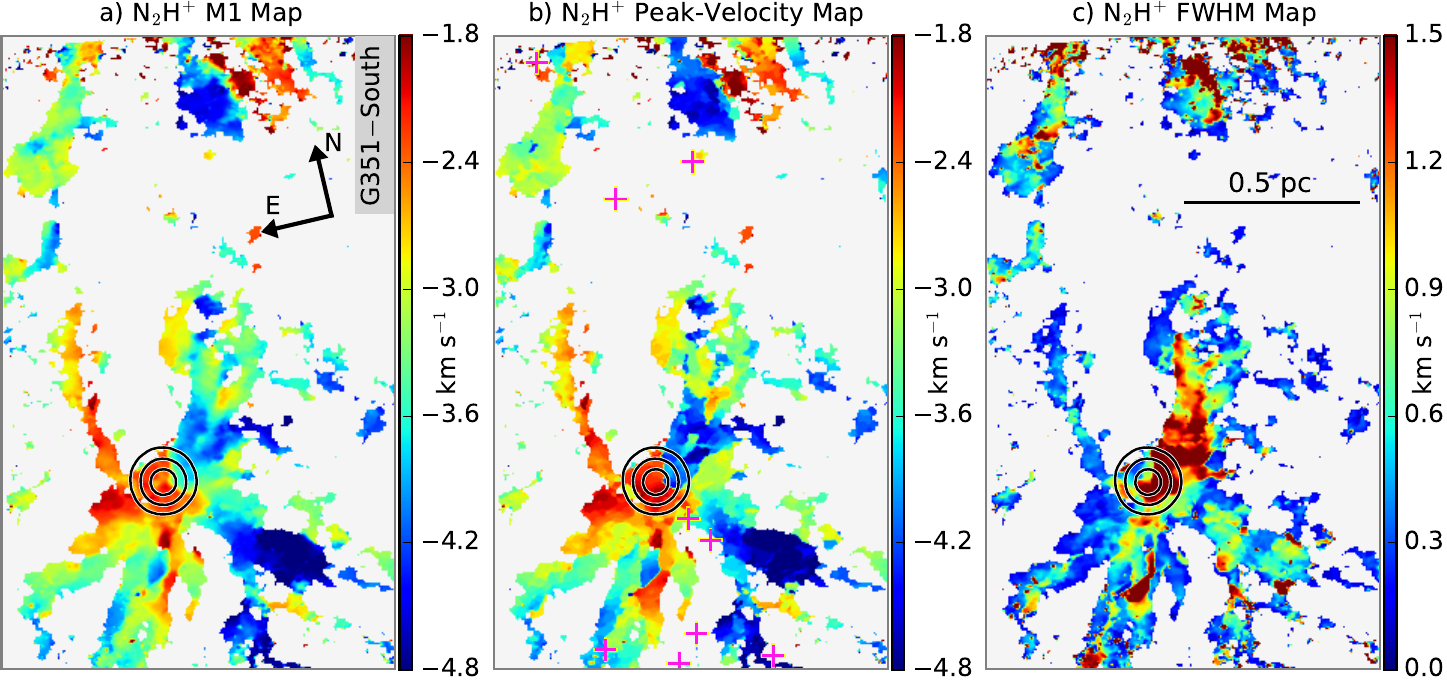}
	\includegraphics[width= \textwidth, trim=0cm 4cm 2cm 5cm, clip]{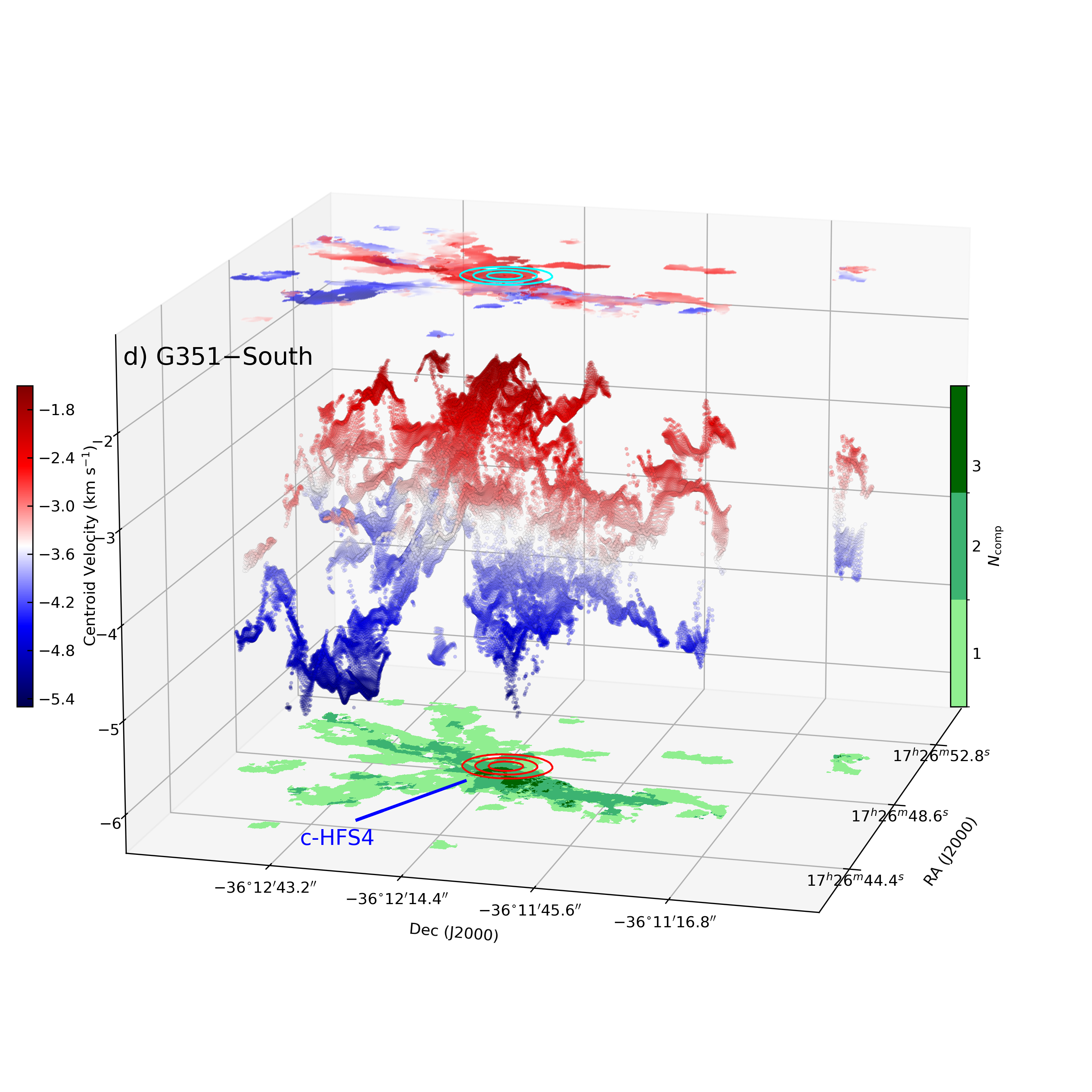}				
	\caption{Panels (a)–(c) show N$_2$H$^{+}$(1--0) M1, peak-velocity, and velocity FWHM maps, respectively, corresponding to the rectangular area highlighted in Figure~\ref{G351_South}c. The positions of YSOs are overlaid using plus symbols in panel (b).
	(d) N$_2$H$^{+}$(1--0) PPV diagram of G351--South, analogous to that of G351--North in Figure~\ref{G351_North_PPV}. The blue line indicates the position of c-HFS4. 
	The contours in panels (a)–(c) and in the RA–Dec plane of panel (d) represent the SMGPS 1.3~GHz radio continuum emission at 0.4, 3.0, and 10.0~mJy~beam$^{-1}$. 
} 
	\label{G351_South_moments}
\end{figure*}

\begin{figure*}
	\centering
	\includegraphics[width= 0.8\textwidth, trim=0cm 0.5cm 0cm 0cm, clip]{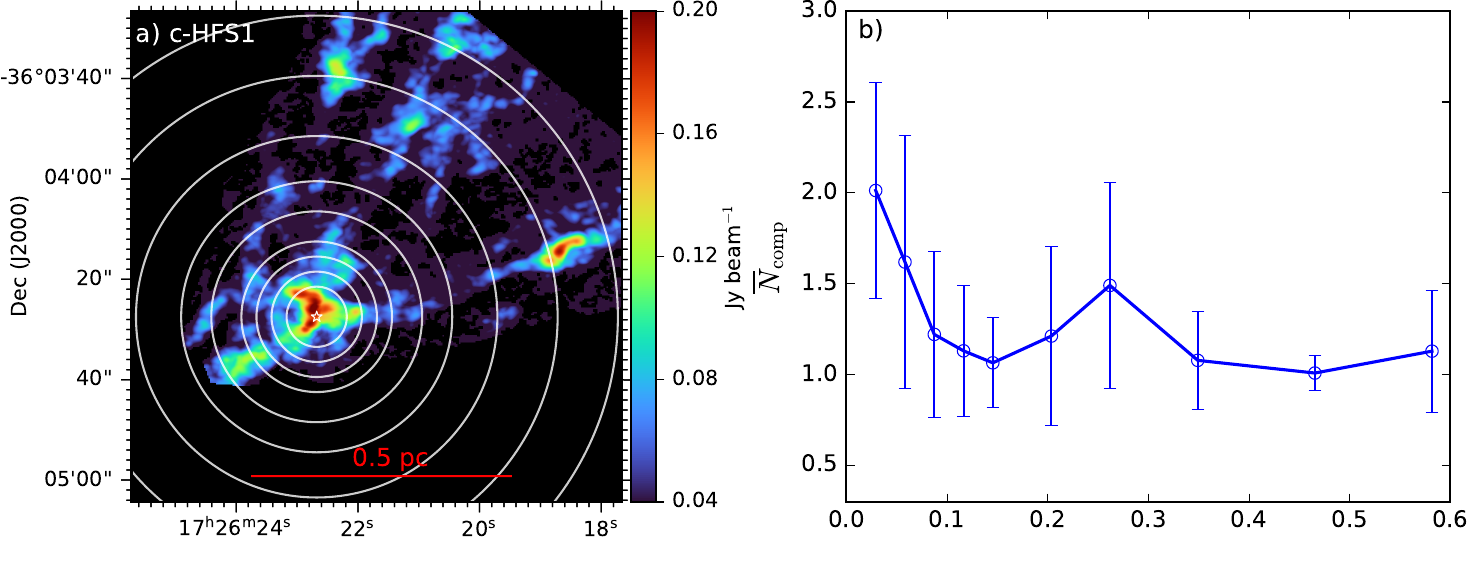}
	\includegraphics[width= 0.8\textwidth, trim=0cm 0.5cm 0cm 0cm, clip]{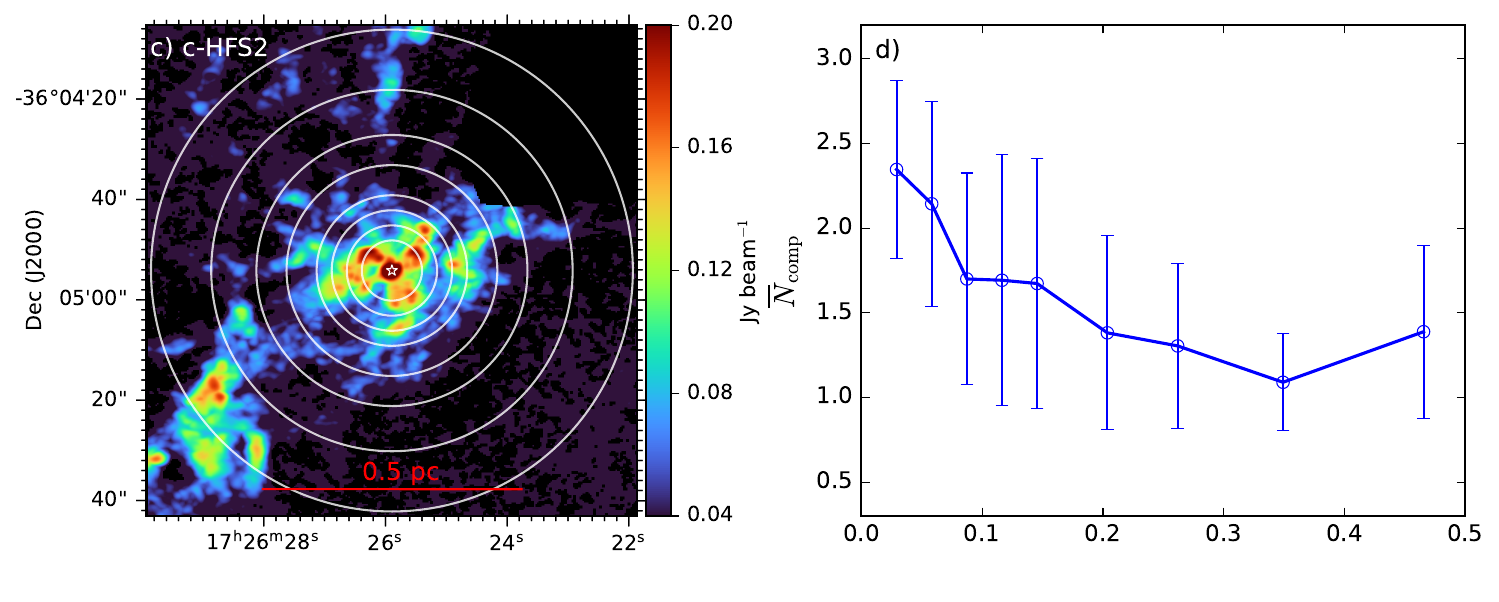}
	\includegraphics[width= 0.8\textwidth, trim=0cm 0.5cm 0cm 0cm, clip]{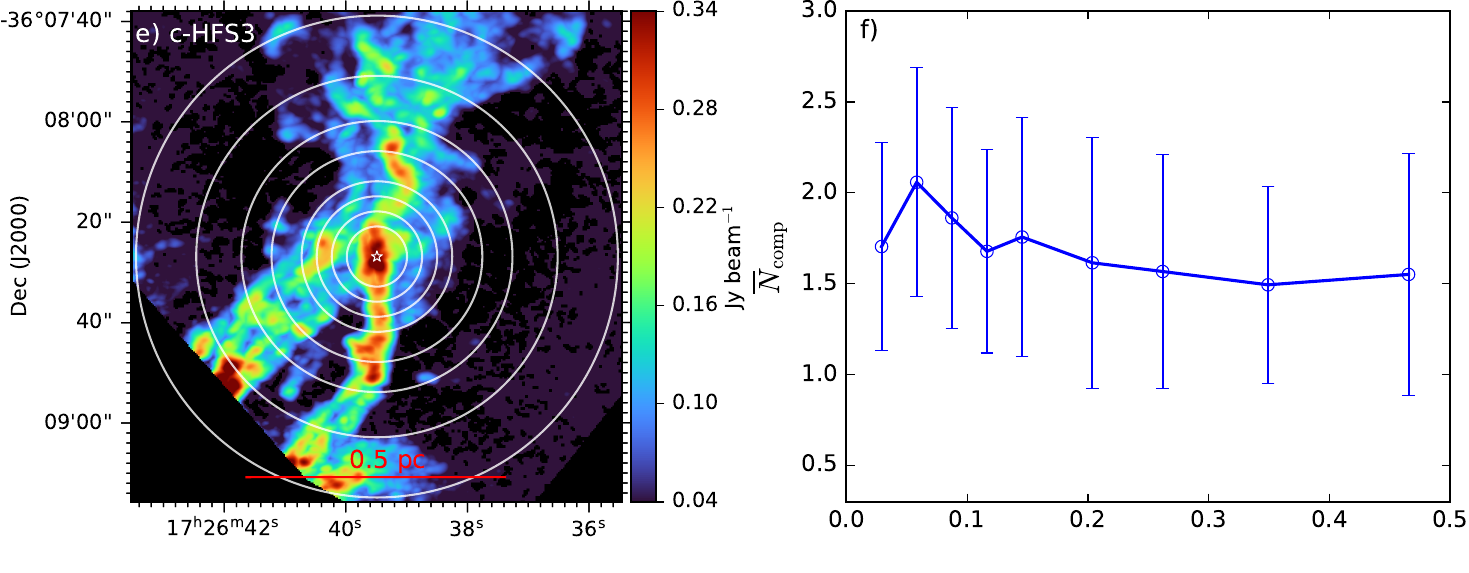}	
	\includegraphics[width= 0.8\textwidth]{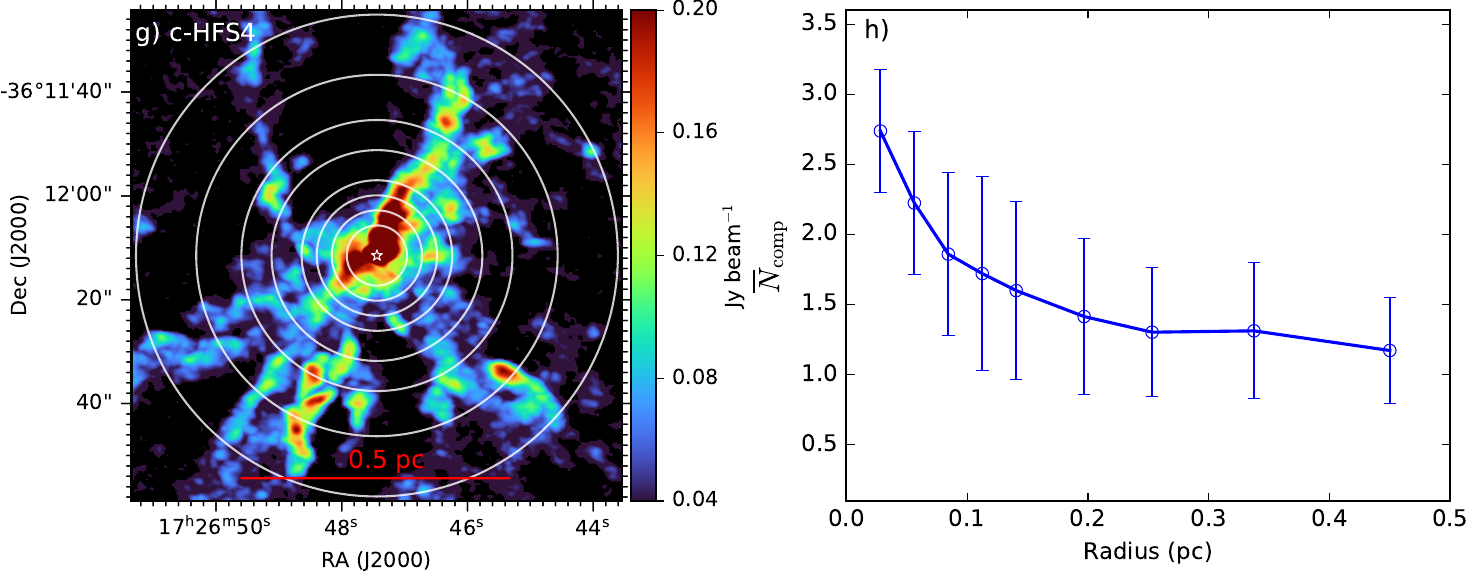}			
	\caption{The left-hand panels show the peak-intensity maps of the c-HFSs, with a scale bar of 0.5~pc in each panel. The average number of Gaussian components ($\overline{N}_{\mathrm{comp}}$) is calculated within the central circular region and successive annular regions, as indicated by white circles.
	In each panel, a star symbol marks the center of the circles.    
	The right-hand panels show the radial profiles of $\overline{N}{\mathrm{comp}}$, with each data point plotted at the outer radius of the region over which the average was calculated. The error bars represent the standard deviations of $N_{\mathrm{comp}}$ within each region.
	} 
	\label{G351-HFS-properties}
\end{figure*}

\begin{figure*}
	\centering
	\includegraphics[width=0.5\textwidth]{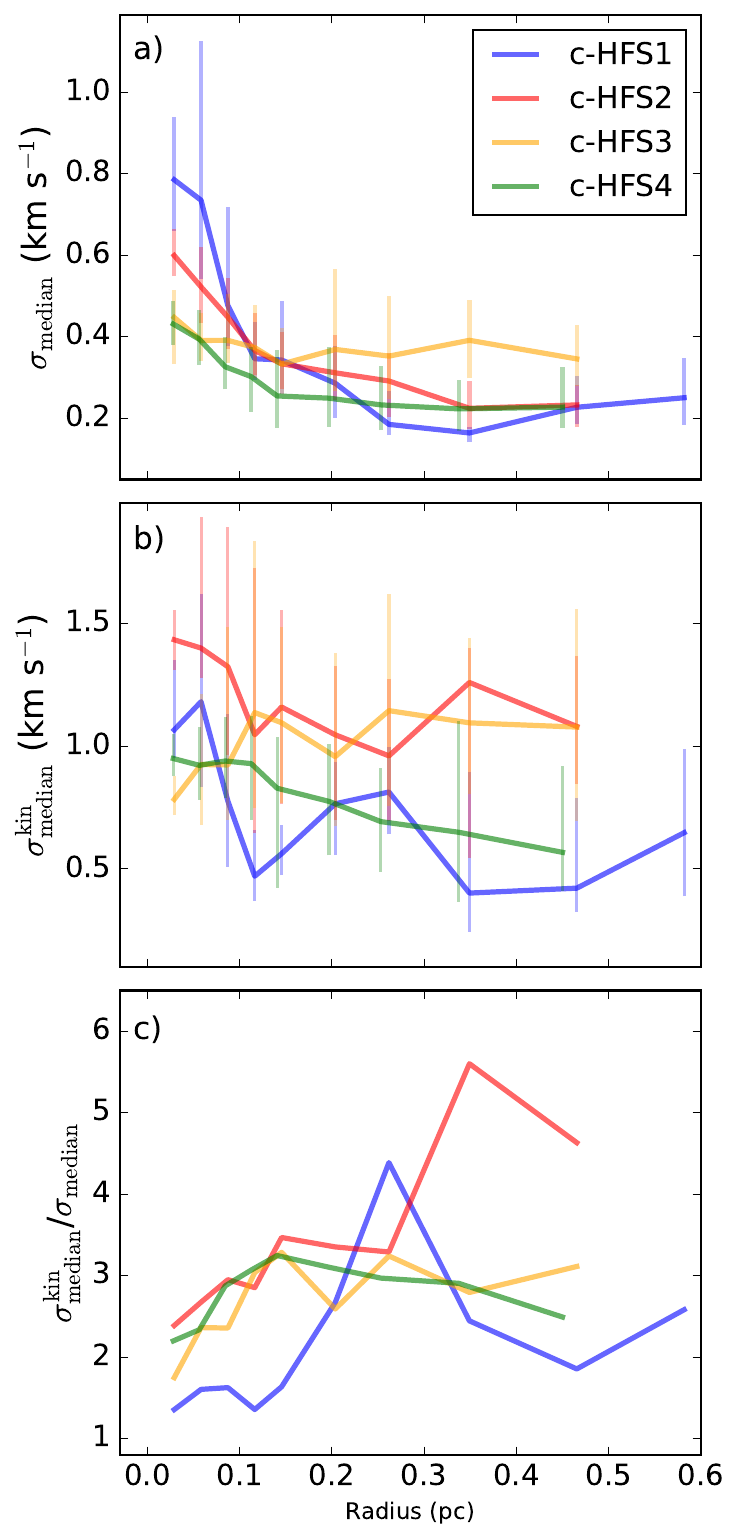}	
	\caption{Panels (a)--(c) show the radial profiles of $\sigma_\mathrm{median}$, $\sigma^\mathrm{kin}_\mathrm{median}$, and $\sigma^\mathrm{kin}_\mathrm{median}/\sigma_\mathrm{median}$, respectively, calculated within the central circular region and successive annular regions, as indicated by the white circles in Figure~\ref{G351-HFS-properties}. The error bars in panels (a) and (b) represent the interquartile ranges of $\sigma$ and $\sigma^\mathrm{kin}$, respectively, within the corresponding regions.} 
	\label{G351-HFS-properties-kin} 
\end{figure*}

Furthermore, \citet{Clarke_2017MNRAS} demonstrated that filaments experiencing a weakly turbulent accretion flow fragment in a two-layered hierarchical pattern, similar to the two-layered fragmentation observed in G351-North (see Figures~\ref{G351_North}a, \ref{G351_North}b and \ref{G351_North_PPV}). Hence, this physical mechanism may also account for the overall two-layered hierarchical patterns observed in other massive filaments, including G35.39$-$0.33, Orion Integral Filament, G140.6$+$0.8, IC~5146 dark streamer, and IRDC~G11.11$-$0.12 \citep{Henshaw_2014MNRAS, Hacar_2018AA, Dewangan_2021MNRAS, Dewangan_2023, Dewangan_2024MNRAS}. 
Interestingly, Figures~\ref{G351_North_moments}a, \ref{G351_North_moments}b, and \ref{G351_North_PPV} reveal a complex network of intertwined filamentary substructures in G351--North, similar to those observed in L1495/B213 complex in Taurus, G35.39$-$0.33, and IC~5146 dark streamer \citep[see Figures 12, 15, and 3 in][respectively]{Hacar_2013AA,Henshaw_2014MNRAS,Dewangan_2023}.
The formation of such structures may be related to the ``fray and fragment'' scenario proposed by \citet[][]{Tafalla_2015AA}. In this framework, large-scale converging gas flows initially give rise to a primary filament. Over time, the combined effects of turbulent motions and self-gravity lead to the development of intertwined filamentary substructures. The intertwined filamentary substructures are also evident in MHD simulations, as shown in Figure~2 of \citet{inoue13}, with their braided morphology further illustrated in Figure~6 of \citet{Fukui_2021PASJ}. Similar structures are also evident in Figure~1 of \citet{Inutsuka_2015}. In such scenario, \citet{Clarke_2017MNRAS} noted that even supercritical filaments containing coherent filamentary substructures do not necessarily undergo global radial collapse. Instead, these substructures can interact at different locations to form high-density regions that are susceptible to star formation and may also become gravitationally unstable, fragmenting into chains of dense cores \citep[e.g.,][]{Tafalla_2015AA}.
\citet{Dewangan_2021MNRAS, Dewangan_2023} showed that the intersection regions of intertwined filamentary substructures are associated with dense clumps and ongoing star formation, as traced by YSOs. Interestingly, the YSO surface density analysis in G351-North reveals that star formation is highly non-uniform, with activity concentrated in specific regions along the filament (see Figure~\ref{G351_North_moments}b). 
The presence of massive clumps and YSO surface density peaks toward the common or intersecting zones of the filamentary substructures in G351 (see Figures~\ref{G351_North_moments}b, \ref{G351_North_PPV}, \ref{G351_South_moments}b, and \ref{G351_South_moments}d) supports the scenario of interacting filamentary substructures described by \citet{Dewangan_2023}. In addition, the presence of YSOs along the filamentary substructures in G351, beyond their interacting zones, supports the interpretation that individual substructures can undergo gravitational collapse, as proposed by \citet{Tafalla_2015AA, Clarke_2017MNRAS}. However, disentangling the relative roles of interactions between filamentary substructures and gravitational collapse in driving the star-forming activity in G351 is beyond the scope of this study.

\subsection{HFSs on parsec-scales: Their Role in Mass Transfer and Possible Formation Mechanisms} \label{role_hfss_G351}
In this study, ALMA N$_2$H$^+$(1--0) observations of G351 reveal several parsec-scale c-HFSs, a class of structures that remains relatively unexplored despite the extensive study of their large-scale counterparts. Mass-accreting hubs exhibit wiggled funnel features in PPV space \citep{Zhou2023AA,Bhadari_2025_AAL}. The detection of parsec-scale c-HFSs within massive filament G351, together with their wiggled funnel features in PPV space (Figures~\ref{G351_North_PPV} and~\ref{G351_South_moments}d), suggests that filamentary gas flows play an important dynamical role across multiple spatial scales by funneling material into localized hubs. This ongoing mass assembly may represent an early stage in the evolution toward a more active star-forming phase, potentially leading to the formation of a rich stellar cluster. 
We estimated that the minimum mass of an expected massive star in ATLASGAL clumps~2, 5, 6, and 7 exceeds 14~$M_{\odot}$ (see Section~\ref{sec_phy_env_G351}). However, when considering the ongoing mass flow through the parsec-scale filaments connected to these clumps, this estimate should be regarded as a lower limit. 

In recent years, an increasing number of parsec-scale HFSs have been identified and shown to play a key role in mass transfer on clump scales \citep[$\sim$1~pc; e.g.,][]{Anderson_2021MNRAS,Zhou_2022MNRAS,Gutierrez_2024AA,Maity_2025_N59,Dewangan_2025_W33, Anderson_2026}; however, their formation mechanisms remain poorly understood. \citet{myers_2009} proposed that HFSs may form when compression of clumpy molecular gas produces a self-gravitating layer containing filamentary structures around a central dense clump.
Numerical simulations by \citet{Clarke_2018MNRAS, Clarke_2020MNRAS} suggest that massive filaments can fragment into parsec-scale filaments due to internal turbulence, likely driven by accretion from the surrounding medium. These parsec-scale filaments may subsequently merge at common junctions, either through their inherent motions \cite[e.g.,][]{Kumar_2020,Kashiwagi_2023ApJ} or under the influence of gravity \cite[e.g.,][]{Banerjee_2006MNRAS,Semadeni_2019} or turbulence \cite[e.g.,][]{padoan_2020}, leading to the formation of parsec-scale HFSs. This mechanism plausibly explains the origin of the c-HFSs in G351, as both $\overline{N}_{\mathrm{comp}}$ and $\sigma_\mathrm{median}$ increase toward the hub. In addition, the elevated $\sigma^\mathrm{kin}_\mathrm{median}/\sigma_\mathrm{median}$ ratios in the outer filamentary regions suggest that relative motions between distinct velocity components make a substantial contribution to the total velocity dispersion. 
However, for c-HFSs located at the filament edges (i.e., c-HFS1 and c-HFS4), an alternative formation mechanism may be end-dominated collapse \citep[EDC; e.g.,][]{pon_2012, Clarke_2015, Bhadari_2020}. In this scenario, differential gravitational acceleration in a supercritical filament causes molecular gas and dust to accumulate toward the filament ends. The higher gas acceleration at the edges results in higher ram pressure, bending the magnetic field lines into a characteristic U-shaped configuration \citep[e.g.,][]{Gomez_2018, Wang_2019, Dewangan_2023}, along which the accumulated material subsequently collapses to form parsec-scale HFSs \citep[see Figure~13 in][]{Wang_2019}. However, confirming whether this mechanism operates in G351 will require high-resolution, highly sensitive dust polarization observations, particularly at the filament edges. 

Using CO molecular line data, \citet{Dewangan_2020MNRAS_W33,Zhou_2023MNRAS} proposed a cloud–cloud collision (CCC) scenario for the W33 complex, which \citet{Dewangan_2025_W33} later extended to explain the formation of multiple parsec-scale HFSs. This interpretation is further supported by several numerical simulation studies, which demonstrate that CCC can lead to the formation of HFSs through the combined effects of turbulence, collisional compression, magnetic fields, and gravity \citep[e.g.,][]{inoue13, Balfour_2015MNRAS, inoue18, Fukui_2021PASJ, Maity_2024_MHD}. In this context, Figure~3 of \citet{Balfour_2015MNRAS} and Figure~1 of \citet{Fukui_2021PASJ} clearly show the formation of several pc-scale HFSs resulting from CCC. Therefore, CCC may also be a potential mechanism for the formation of parsec-scale HFSs. However, investigating this possibility in the target source is beyond the scope of this study.
Notably, shocks driven by supernova remnants or expanding {\htwo} regions may produce parsec-scale HFSs through interactions with dense clouds \citep{Nozaki_2026ApJ}. However, as discussed in Appendix~B, we find no observational evidence for such large-scale interactions in G351, suggesting that this scenario may not be relevant to the formation of c-HFSs in this target source.

\section{Summary and Conclusions}
\label{Summary_G351}
To explore the role of filaments in star formation, we carried out a comprehensive multi-wavelength observational study of G351, incorporating Spitzer 8~$\mu$m data, SMGPS 1.3~GHz radio continuum observations, and new high-resolution ALMA N$_2$H$^{+}$(1–0) data. The main results of this study are summarized below.

\begin{itemize}

\item The YSOs in G351 are widespread, but star formation is concentrated in specific regions along the filament, which hosts several clumps that are either forming massive stars or are potential sites of massive star formation. The minimum mass of expected massive stars in clumps~2, 5, 6, and 7 exceeds $14\,M_{\odot}$.

\item Depending on its inclination and the internal support from thermal pressure, turbulence, and magnetic fields, G351 is likely near-critical or marginally supercritical, approaching global gravitational collapse. This may explain the relatively low star formation activity observed in it.

\item ALMA N$_2$H$^{+}$(1–0) observations reveal intertwined, velocity-coherent substructures within a single massive filament, whose intersections are spatially associated with massive clumps and peaks in the YSO surface density.

\item We have identified multiple parsec-scale candidate HFSs using N$_2$H$^{+}$(1–0) data. Gaussian fitting of the N$_2$H$^{+}$(1--0) spectra using {\tt SCOUSEPY} identifies multiple velocity components, with both the number of components and the velocity dispersion increasing toward the hubs.

\item The higher $\sigma^\mathrm{kin}_\mathrm{median}/\sigma_\mathrm{median}$ ratios in the outer filamentary regions indicate that relative motions among distinct velocity components play an important role in shaping the overall velocity dispersion. This suggests that HFSs may have formed through the merging of parsec-scale filaments.

\item The intertwined substructures of G351, together with filamentary gas flows within parsec-scale candidate HFSs, may contribute to the formation of high-density regions that provide favorable conditions for massive star formation.

\end{itemize}

Overall, this study presents a comprehensive view of G351, from its large-scale gas distribution to its small-scale ($\sim$1\,pc) structure and kinematics, and investigates their connection to star formation.

\section*{Acknowledgments}
We thank the anonymous referee for providing valuable comments and suggestions that improved the scientific content of this paper. 
The study at the Physical Research Laboratory (PRL) is funded by the Department of Space, Government of India. A.K.M. acknowledges support from JSPS KAKENHI Grant Number JP26KF0052 and thanks S. D. Reyes-Reyes for providing the list of YSOs reported in their study. R.K.Y. gratefully acknowledges the support from the Fundamental Fund of Thailand Science Research and Innovation (TSRI, confirmation no. FFB680072/0269) through the National Astronomical Research Institute of Thailand (Public Organization). O.R.J. gratefully acknowledges PRL for a Ph.D. research fellowship. D.K.O. acknowledges the support of the Department of Atomic Energy, Government of India, under Project Identification No. RTI 4012.
N.S.G. gratefully acknowledges support from ANID Beca Doctorado Nacional 21250244. A.S. gratefully acknowledges support by the Fondecyt Regular (project code 1220610), and ANID BASAL project FB210003.
This work is based [in part] on observations made with the Spitzer Space Telescope, which is operated by the Jet Propulsion Laboratory, California Institute of Technology, under a contract with NASA. This paper makes use of the following ALMA data: ADS/JAO.ALMA\#2023.1.00415.S ALMA is a partnership of ESO (representing its member states), NSF (USA) and NINS (Japan), together with NRC (Canada), NSTC and ASIAA (Taiwan), and KASI (Republic of Korea), in cooperation with the Republic of Chile. The Joint ALMA Observatory is operated by ESO, AUI/NRAO and NAOJ. 
The MeerKAT telescope is operated by the South African Radio Astronomy Observatory, which is a facility of the National Research Foundation, an agency of the Department of Science and Innovation. This research has made use of the VizieR catalogue access tool, CDS, Strasbourg, France (DOI: 10.26093/cds/vizier). The original description of the VizieR service was published in 2000, A\&AS 143, 23.
We acknowledge the use of DS9,\footnote{\url{https://sites.google.com/cfa.harvard.edu/saoimageds9}} CASA \citep{McMullin_2007ASPC,CASA_Team_2022PASP}, IDL \citep{Landsman_1993ASPC}, Astropy\footnote{\url{http://www.astropy.org}} (\citealt{astropy13,astropy18}), and Spectral-Cube\footnote{\url{https://spectral-cube.readthedocs.io/en/latest/}} in this work.

\section*{Data availability}
The Spitzer GLIMPSE 8~$\mu$m images were retrieved from the NASA/IPAC Infrared Science Archive (IRSA).\footnote{\url{https://irsa.ipac.caltech.edu/frontpage/}}
The Planck$+$ATLASGAL 870~$\mu$m continuum maps were obtained from the ATLASGAL database.\footnote{\url{https://atlasgal.mpifr-bonn.mpg.de/cgi-bin/ATLASGAL_DATABASE.cgi}}
The SMGPS 1.3~GHz continuum data were obtained from the public data release.\footnote{\url{https://archive-gw-1.kat.ac.za/public/repository/10.48479/3wfd-e270/index.html}}
The ThrUMMS $^{12}$CO(1--0) data were retrieved from IRSA as part of Data Release 6 (DR6).\footnote{\url{https://irsa.ipac.caltech.edu/data/ThrUMMS/overview.html}}
The ALMA FITS files used in this work were retrieved from the ALMA Science Archive.\footnote{\url{http://jvo.nao.ac.jp/portal/alma/archive.do}}

\bibliographystyle{mnras}
\bibliography{References_G351}{}

\appendix

\section{hyperfine components of N$_2$H$^{+}$(1--0) line emission} \label{appendix_hyperfine}

\begin{figure*}
	\centering	
	\includegraphics[width=0.3\textwidth,trim=10 220 10 220, clip]{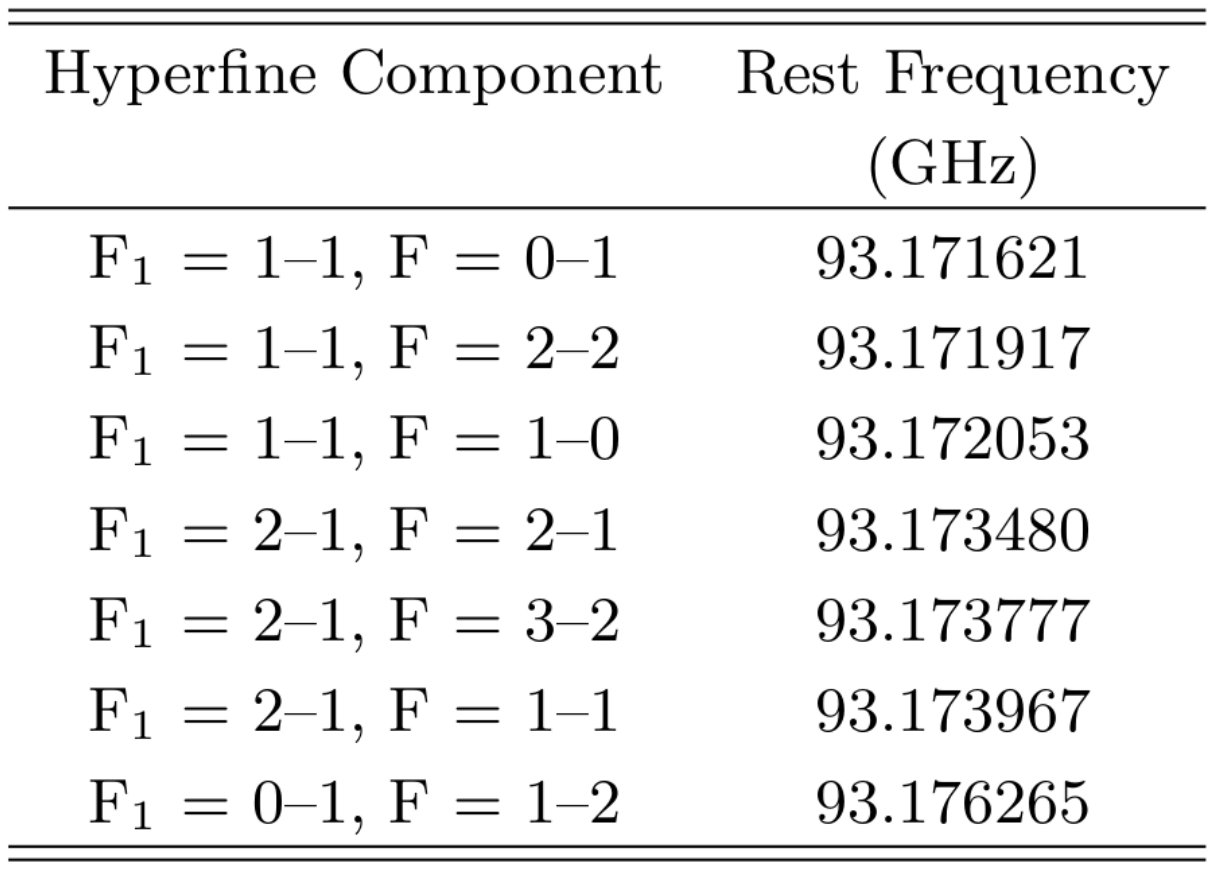}
	\includegraphics[width=0.8\textwidth]{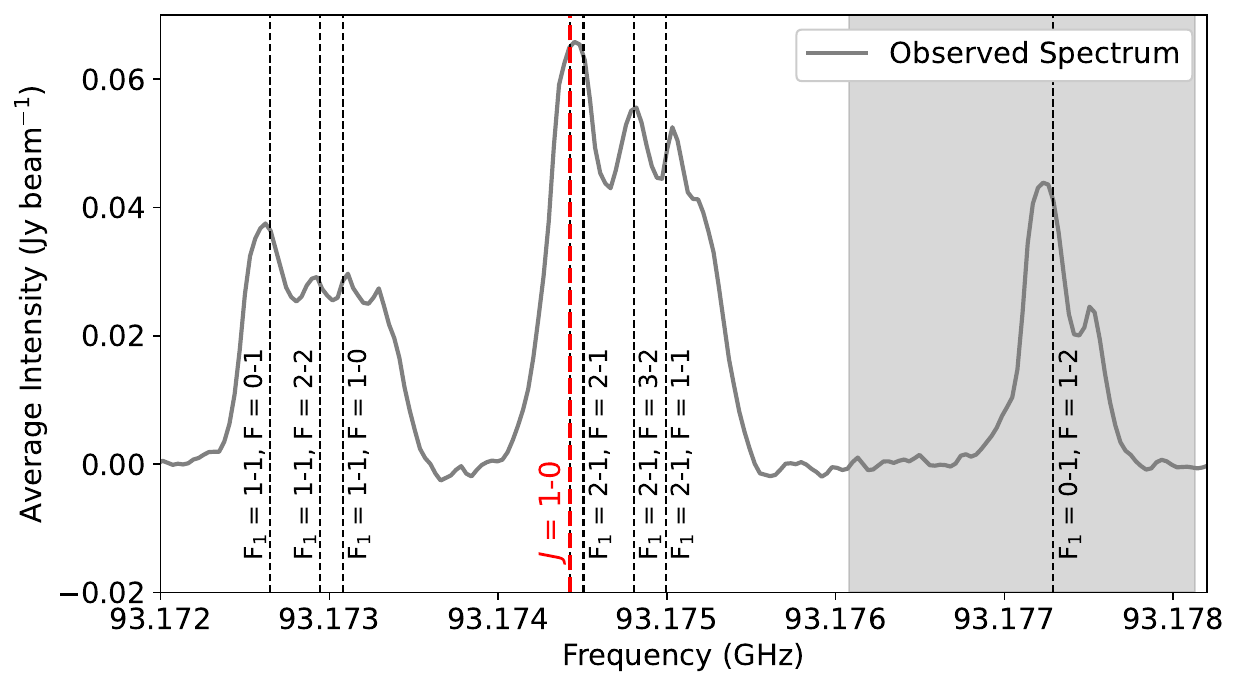}
	\caption{The observed N$_2$H$^{+}$(1–0) spectrum, which is averaged over a circular region (RA = 17$^{\rm h}$26$^{\rm m}$46.003$^{\rm s}$ and Dec = $-$36$^\circ$11$^{\prime}$42\rlap{$^{\prime\prime}$}\,.20 and radius $\sim$10\rlap{$^{\prime\prime}$}~~). The N$_2$H$^{+}$(1–0) transition and its hyperfine components are shown using dashed lines for a systemic velocity of $-3.3$~km~s$^{-1}$. The gray-shaded area indicates the velocity range of [$-6.0$, $0.6$]~km~s$^{-1}$. The rest frequencies of the hyperfine components are provided above, obtained from the Common Astronomy Software Applications, which uses the Splatalogue spectral line database \citep{Remijan_2007AAS}.} 
	\label{Spectrum_N2H+}
\end{figure*}

Figure~\ref{Spectrum_N2H+} presents the observed spectrum overlaid with the N$_2$H$^{+}$(1–0) line and its seven hyperfine components, showing that ALMA data do not resolve the individual hyperfine components of the N$_2$H$^{+}$(1–0) triplets (F$_1$ = 1–1 and 2–1), which therefore appear blended.


\newpage
\section{Large-Scale Environmental of G351} \label{g351_large_scale}
\begin{figure*}
	\centering
	\includegraphics[width= 0.8\textwidth]{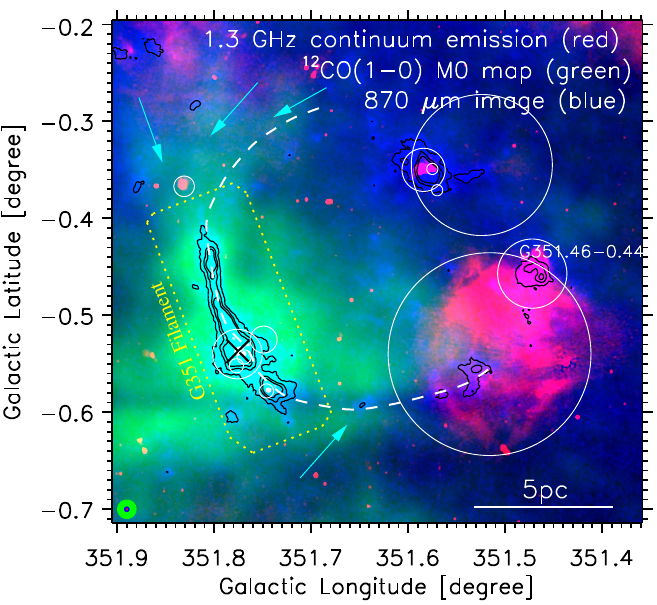}
	\caption{A three-color composite image of the extended environment of G351, combining SMGPS 1.3~GHz radio continuum emission (red), ThrUMMS $^{12}$CO(1--0) M0 map for velocity range of [$-$5.9, 0.7] km s$^{-1}$ (green), and Planck$+$ATLASGAL 870~$\mu$m emission (blue). The contours represent the Planck$+$ATLASGAL 870~$\mu$m emission at 0.85, 1.4, and  2.0~Jy~beam$^{-1}$.
	Cyan arrows indicate regions of diffuse molecular gas emission. The curved molecular gas distribution of G351 is highlighted by a dashed semicircle, and the cross symbol marks the position of IRAS~17233--3606. The white circles indicate the locations and sizes of the {\htwo} regions reported in the WISE Catalog of Galactic {\htwo} Regions \citep[][]{Anderson_2014}. The {\htwo} region G351.46$-$0.44 is marked in the figure. The beam sizes of the datasets are indicated by the corresponding colors in the bottom-left corner of the figure. A scale bar of 5~pc is shown for $d = 2$\,kpc.} 
	\label{large_G351}
\end{figure*}

A wider area containing G351 is shown in Figure~\ref{large_G351}, using Planck$+$ATLASGAL 870~$\mu$m emission, ThrUMMS $^{12}$CO(1--0) line data, and SMGPS 1.3~GHz radio continuum emission. G351 is embedded within a curved, diffuse, and spatially extended gas structure, as revealed by Planck$+$ATLASGAL 870~$\mu$m emission and ThrUMMS $^{12}$CO(1--0) data over a wide field (see Figure~\ref{large_G351}). By examining the Herschel $N$(H$_2$) column density map, \citet{Zavagno2023AA} indicated that G351 might be located at the edge of a bubble. Hence, the curved geometry of the diffuse gas hints that G351 may have been influenced by larger-scale processes, such as compression from nearby expanding {\htwo} regions or {\hone} shells \citep[][]{Elmegreen_1977ApJ,Ehlerova_2013AA,Inutsuka_2015,Clarke_2023MNRAS}. 
\citet{Zavagno2023AA} proposed that the bright ionized region toward G351.46$-$0.44 could possibly influence G351. However, using the SMGPS 1.3 GHz radio continuum data, we find that this ionized region does not extend to G351 and is unlikely to be influencing it. 
In addition to the SMGPS radio continuum data, we have examined the WISE Catalog of Galactic {\htwo} Regions \citep[][]{Anderson_2014}. The catalogued {\htwo} regions (see the white circles in Figure~\ref{large_G351}) show no evidence for an extended (i.e., $\sim$10~pc) ionized region associated with G351.

To check for the presence of any {\hone} shells associated with G351, we examined the 21-cm line emission from the Southern Galactic Plane Survey \citep[SGPS; resolution $\sim$2.17{\am}][]{McClure-Griffiths_2005ApJS}. However, we do not detect any {\hone} shell-like structure associated with G351. In addition, the list of Galactic {\hone} shells catalogued in the Leiden/Argentina/Bonn HI survey was explored \citep{Ehlerova_2013AA}; however, no {\hone} shells were found to be associated with G351.
We further examined the Galactic Supernova Remnant Catalogue compiled by \citep[][]{Green_2025yCat.7297} and found no evidence for a supernova remnant associated with G351. Hence, although the morphology of G351 suggests that it may be influenced by large-scale processes, as proposed by \citet{Zavagno2023AA}, we find no conclusive evidence for a specific triggering mechanism in this study. However, future observations with more sensitive radio continuum and {\hone} data could help address this issue and identify the possible triggering mechanism and its effects on the physical properties of G351.

\newpage
\section{N$_2$H$^{+}$(1--0) moment-0 maps for narrow velocity intervals} \label{appendix_channel_maps}
\begin{figure*}
	\centering
	\includegraphics[width=1.0\textwidth]{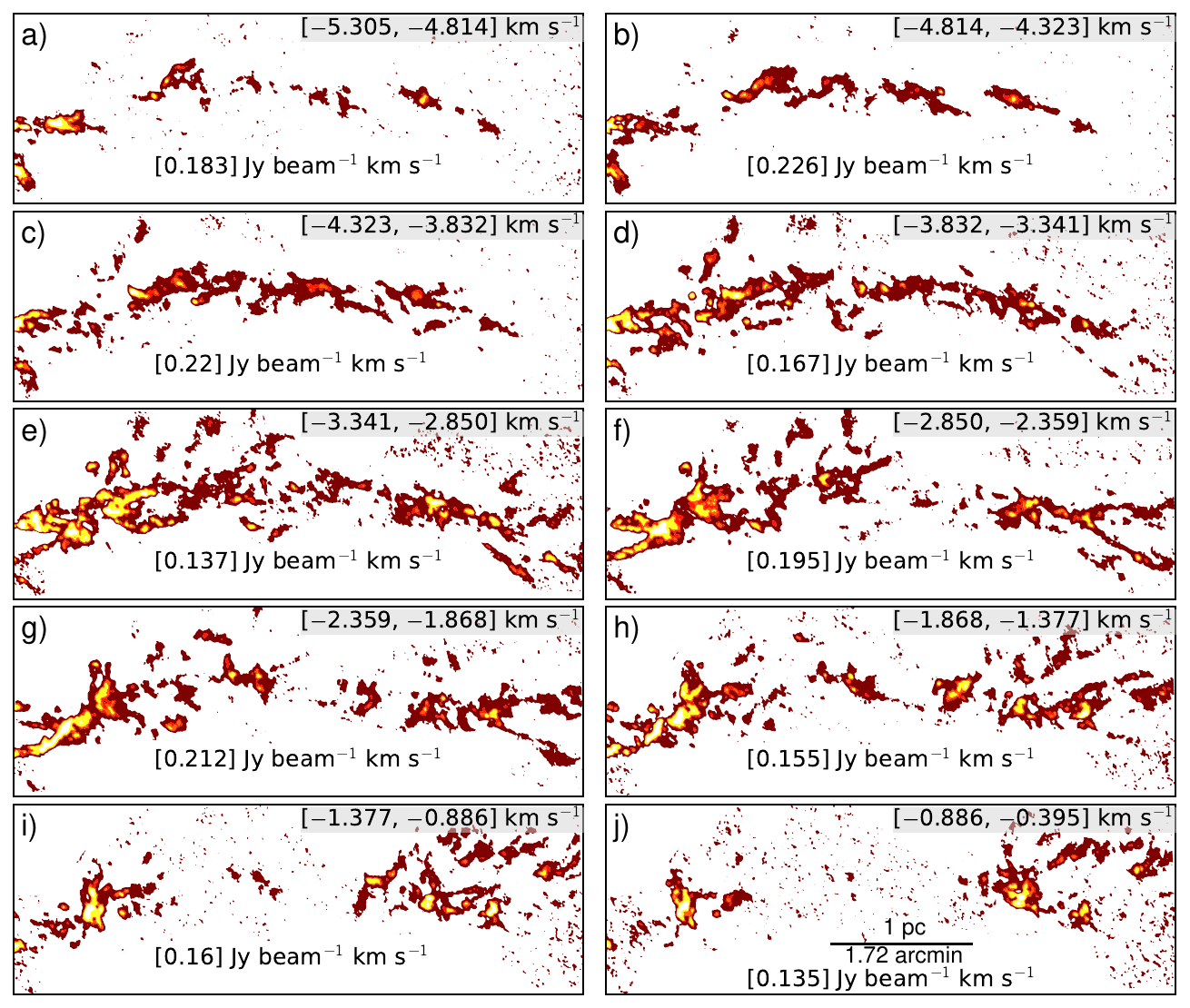}
	\caption{(a)–(j) N$_2$H$^+$(1--0) moment-0 maps of G351--North are shown using filled contours for the rectangular area highlighted in Figure~\ref{G351_North}c. The velocity ranges and corresponding peak moment-0 values are indicated in each panel. Contour levels are at [0.04, 0.20, 0.25, 0.30, and 0.50] $\times$ the peak moment-0 value. A scale bar of 1 pc is shown in panel (j).} 
	\label{channel_north}
\end{figure*}

\begin{figure*}
	\centering
	\includegraphics[width=1.0\textwidth]{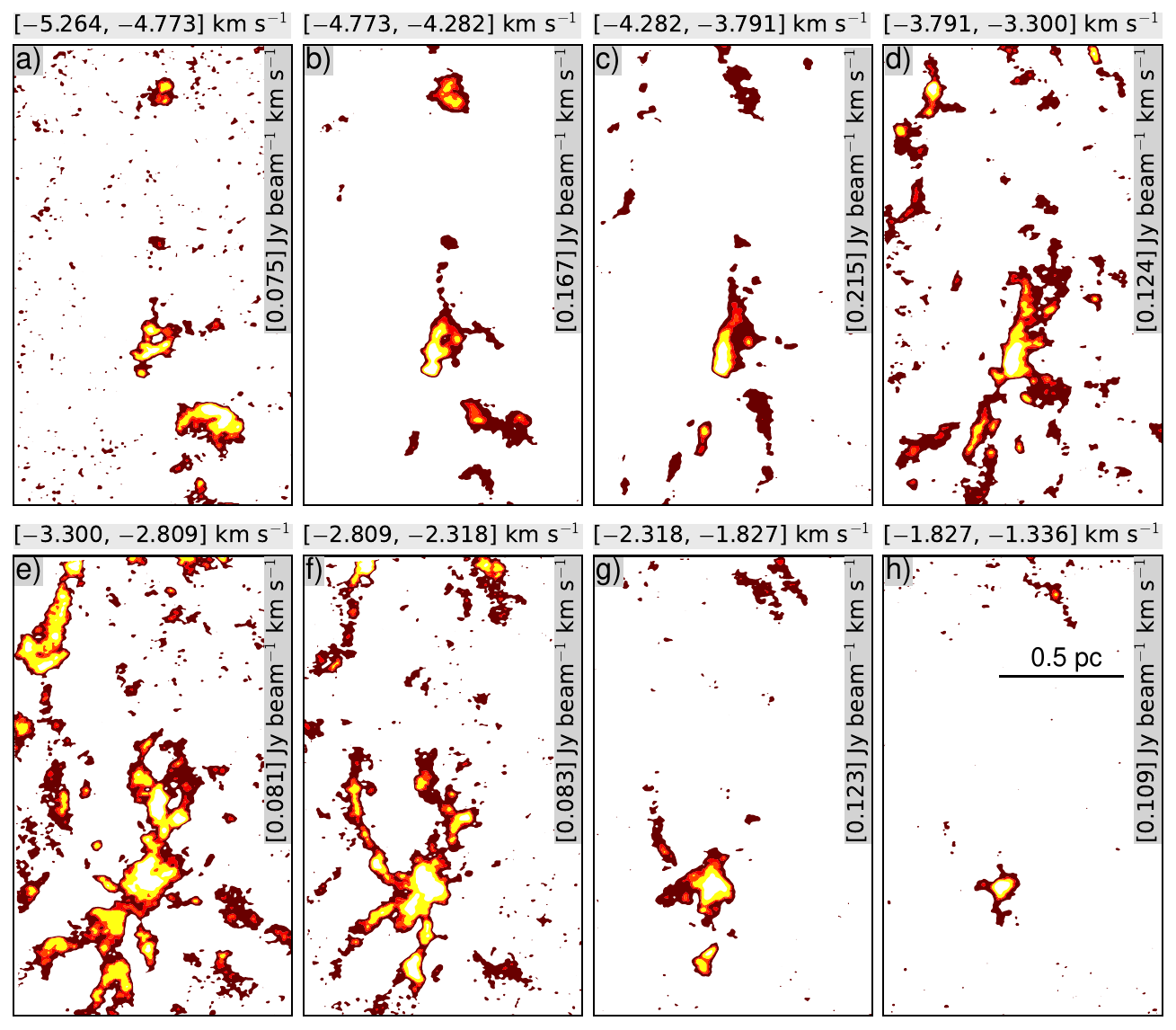}
	\caption{(a)–(h) N$_2$H$^+$(1--0) moment-0 maps of G351--South are shown using filled contours for the rectangular area highlighted in Figure~\ref{G351_South}c. The velocity ranges and corresponding peak moment-0 values are indicated in each panel. Contour levels are at [0.08, 0.20, 0.25, 0.30, and 0.50] $\times$ the peak moment-0 value. A 
	scale bar of 0.5 pc is shown in panel (h).} 
	\label{channel_south}
\end{figure*}

For G351--North and G351--South, the N$_2$H$^{+}$(1--0) moment-0 maps over narrow velocity intervals are shown in Figures~\ref{channel_north} and~\ref{channel_south}, respectively.

\end{document}